\documentclass{aa}

\usepackage{natbib}
\usepackage{graphicx}
\usepackage{txfonts}
\usepackage{epsfig}
\usepackage{times}
\usepackage{rotating}
\usepackage{float}
\usepackage[caption = false]{subfig}
\usepackage{setspace}
\usepackage{lscape}
\usepackage{epstopdf}
\usepackage{tabularx}
\usepackage{caption}
\usepackage{amsmath}
\usepackage{lineno}
\usepackage{placeins}

\begin{document}

\title{Galaxy quenching in the mass–structure–environment space}

\author{Guangwen Chen\inst{1,2}, J. Alfonso L. Aguerri\inst{1,2}\fnmsep\thanks{Corresponding author: jalfonso@iac.es}, Carlos del Burgo\inst{1,2}, Stefano Zarattini\inst{3}}

\institute{Instituto de Astrof\'isica de Canarias, Calle Vía L\'actea s/n, 38205 La Laguna, Tenerife, Spain 
\and Departamento de Astrof\'isica, Universidad de La Laguna, 38200 La Laguna, Tenerife, Spain
\and Centro de Estudios de F\'isica del Cosmos de Arag\'on (CEFCA), Plaza San Juan 1, 44001 Teruel, Spain}

\date{\today}

\abstract
{The cessation of star formation in galaxies is known to correlate with stellar mass, galaxy structure, and environment. While previous studies have established the importance of each parameter, analyses have generally focused either on their individual effects or within two-dimensional parameter spaces. As a result, the relative roles of the three parameters in shaping the quenched galaxy population remain uncertain.
}
{We investigate the distribution of quenched galaxies in the three-dimensional parameter space defined by stellar mass, compactness, and local environment, and assess the relative importance and independence of the corresponding quenching channels.
}
{We analysed a sample of $\sim 89\,000$ nearby galaxies ($z<0.05$) drawn from the SDSS-DR16 and DESI-DR1 spectroscopic surveys. For each galaxy, we determined stellar mass, a mass-normalised size percentile as a proxy for galaxy compactness, and local overdensity. Using these quantities, we constructed the three-dimensional distribution of the red galaxy fraction and the corresponding quenching efficiencies. We also quantified the relative importance of the three parameters through a combination of statistical and machine-learning techniques.
}
{The red galaxy fraction exhibits a smooth three-dimensional distribution in the space of stellar mass, compactness, and local environment, suggesting that galaxy quenching cannot be described by any single parameter alone. Across all statistical metrics, stellar mass is the dominant predictor of the red fraction (accounting for $\sim 50-60 \%$), followed by compactness ($\sim25-35\%$) and then local environment ($\sim 10-20\%$). The quenching efficiencies likewise reveal the same ordering in the relative importance of the three quenching channels. The independent-channel model reproduces the overall three-dimensional distribution, but coherent spatial residuals indicate departures from complete independence between the three quenching channels.
} 
{Our results indicate that galaxy quenching can be described as a three-dimensional process governed by stellar mass, galaxy structure, and environment. Rather than representing independent quenching pathways, the three channels act in a partially coupled manner to shape the transition from star-forming to quiescent galaxies.
}


\authorrunning{Chen et al}
\titlerunning{Galaxy quenching in the mass–structure–environment space} 

\maketitle
\nolinenumbers

\section{Introduction}
\label{sec:intro}

Galaxies in the local Universe exhibit a well-known bimodality, separating into blue, star-forming systems and red, quiescent systems. This bimodality is evident in two fundamental observational relations: the relation between stellar mass and galaxy colour, known as the colour--mass diagram \citep[e.g.][]{Strateva2001,Baldry2004,Bell2004,Baldry2006}, and the correlation between stellar mass and star formation rate, commonly referred to as the star-forming main sequence \citep[e.g.][]{Brinchmann2004,Noeske2007,Speagle2014,Renzini2015}. The existence of the star-forming main sequence indicates that most star-forming galaxies build up their stellar mass through a relatively self-regulated mode of star formation over cosmological timescales \citep[e.g.][]{Bouche2010,Dave2012,Dekel2014}. However, a significant fraction of galaxies have ceased forming stars and populate the so-called quiescent population.

Understanding the physical processes responsible for the cessation of star formation, commonly referred to as galaxy quenching, remains a central challenge in galaxy evolution. Over the past two decades, numerous observational and theoretical studies have sought to identify the galaxy properties most closely connected to quenching and to determine the mechanisms that drive the transition from star-forming galaxies to quiescent systems \citep[e.g.][]{Peng2010,Peng2012,Woo2015,Wang2018,Bluck2020}.

Several physical mechanisms have been proposed to explain the shutdown of star formation in galaxies. Environmental processes, including ram-pressure stripping, tidal interactions, harassment, and starvation, can remove or suppress the gas supply of galaxies residing in dense environments, primarily affecting satellites rather than centrals \citep[e.g.][]{Boselli2006,Peng2010,Peng2012,Wetzel2013}.
In contrast, internal mechanisms are thought to operate independently of the local environment. Halo quenching arises when dark matter haloes exceed a critical mass, leading to the formation of stable virial shocks that prevent the efficient accretion of cold gas onto galaxies \citep{Birnboim2003,Dekel2006}. Feedback from active galactic nuclei (AGN) can further suppress star formation by heating or expelling the interstellar medium \citep[e.g.][]{Croton2006,Fabian2012}. Finally, the growth of central stellar concentrations may stabilise gaseous discs against gravitational collapse, reducing their ability to form stars, a process commonly referred to as morphological quenching \citep{Martig2009,Martig2013}. In several cases, structural parameters have been found to correlate with quiescence more strongly than either total stellar mass or environment \citep[e.g.][]{Woo2015,Teimoorinia2016,Bluck2016,Bluck2020,Hong2023}.

Despite considerable progress, the relative importance of these mechanisms remains uncertain. Previous studies have primarily investigated galaxy quenching as a function of two variables, most commonly stellar mass and environment \citep[e.g.][]{Baldry2006,Peng2010,Peng2012}, or stellar mass and structural properties \citep[e.g.][]{Fang2013,Omand2014,Woo2015,Bluck2020,Xu2021}. More recently, multivariate approaches based on machine-learning techniques have explored the predictive power of a larger number of galaxy parameters \citep[e.g.][]{Teimoorinia2016,Bluck2020,Chen2020,Piotrowska2022}. 
However, these studies generally focused on predictive performance or parameter importance rather than on the distribution of quenched galaxies within the three-dimensional (3D) space defined by stellar mass, structure, and environment.

Considering these three quantities simultaneously is important because they are closely intertwined in the observed galaxy population \citep[e.g.][]{Kauffmann2004}, making it difficult to disentangle the relative influence of each parameter from two-dimensional projections alone. As a result, apparent correlations between quenching and a given galaxy property may partly reflect its underlying correlations with other variables. Exploring the full mass--structure--environment space therefore provides a more complete framework for assessing the relative importance of the different physical mechanisms proposed to explain galaxy quenching and for determining whether the observed quenched population can be understood through a unified description involving these three fundamental parameters.

In this work, we address these questions using a large and composite nearby galaxy sample constructed from the Sloan Digital Sky Survey Data Release 16 \citep[SDSS-DR16;][]{Ahumada2020} and the Dark Energy Spectroscopic Instrument Data Release 1 \citep[DESI-DR1;][]{DESI2026}. Red galaxies are widely regarded as an observational proxy for the quenched galaxy population because they are typically dominated by older stellar populations with little or no ongoing star formation \citep[e.g.][]{Peng2010,Peng2012,Kovac2014}. We therefore use the red galaxy fraction to construct its three-dimensional distribution in the space of stellar mass, a mass-normalised size percentile that serves as a tracer of galaxy structure by quantifying compactness, and local galaxy overdensity as a measure of the local environment.

This paper is organised as follows. In Section~\ref{sec:data}, we describe the galaxy sample, the statistical corrections, and the galaxy properties. The main results are presented in Section~\ref{sec:result}. Sections~\ref{sec:discussion} and~\ref{sec:conclusions} present the discussion and conclusions of this work. Throughout this paper, we adopt a $\Lambda$CDM cosmology with $\Omega_m = 0.3$, $\Omega_\Lambda = 0.7$, and $H_0 = 70\,\mathrm{km\,s^{-1}\,Mpc^{-1}}$.

\section{Data and Methodology} \label{sec:data}

The goal of this section is to introduce the galaxy sample and define the galaxy properties used in the analysis. Moreover, we describe the construction of the 3D red fraction distribution.

\subsection{Data and sample definition} \label{subsec:data}

The spectroscopic completeness of the SDSS-DR16 catalogue decreases towards fainter magnitudes. For reference, the legacy SDSS Main Galaxy Sample is approximately complete to an apparent magnitude of $m_r=17.77$ \citep{Strauss2002}, which at $z=0.05$ corresponds to galaxies with $M_r\sim-19$ or stellar masses of $M_\star\sim10^{9.5}M_\odot$. To improve the spectroscopic completeness and extend the sample towards lower stellar masses, we cross-matched the SDSS photometric catalogue with DESI-DR1, which provides additional spectroscopic redshifts, particularly in regions where SDSS spectroscopic coverage is incomplete. 

Although the sample contains only objects classified as galaxies in SDSS-DR16, contamination from misclassified stars may still occur, especially at faint magnitudes. To minimise this effect, we applied an additional selection in the $m_r$--$\mu_{50,r}$ plane, where $m_r$ is the Petrosian $r$-band magnitude and $\mu_{50,r}$ is the mean surface brightness within the half-light radius.\footnote{$\mu_{50,r}=m_r+2.5\log_{10}(2\pi R_{50}^{2})$, where $R_{50}$ is the SDSS $r$-band Petrosian half-light radius in arcseconds.} This diagnostic has been widely used to improve star--galaxy separation \citep{Sanchez-Janssen2005,Aguerri2020,Zarattini2025}. The resulting SDSS-DR16+DESI-DR1 catalogue contains 4\,101\,683 galaxies with spectroscopic redshifts extending to $z\sim0.6$. 

This dataset is used to investigate the dependence of galaxy quenching on stellar mass, compactness, and local environment in the nearby Universe. The definitions and derivations of the stellar masses and other galaxy properties used throughout this study are described in Sect.~\ref{subsec:pro}. This extended catalogue has also been used by \citet{Chen2026} to analyse the properties of compact galaxies in the local Universe.

\subsection{Sample selection and statistical weights} \label{subsec:weight}

\begin{figure}
    \centering
    \includegraphics[scale=0.525]{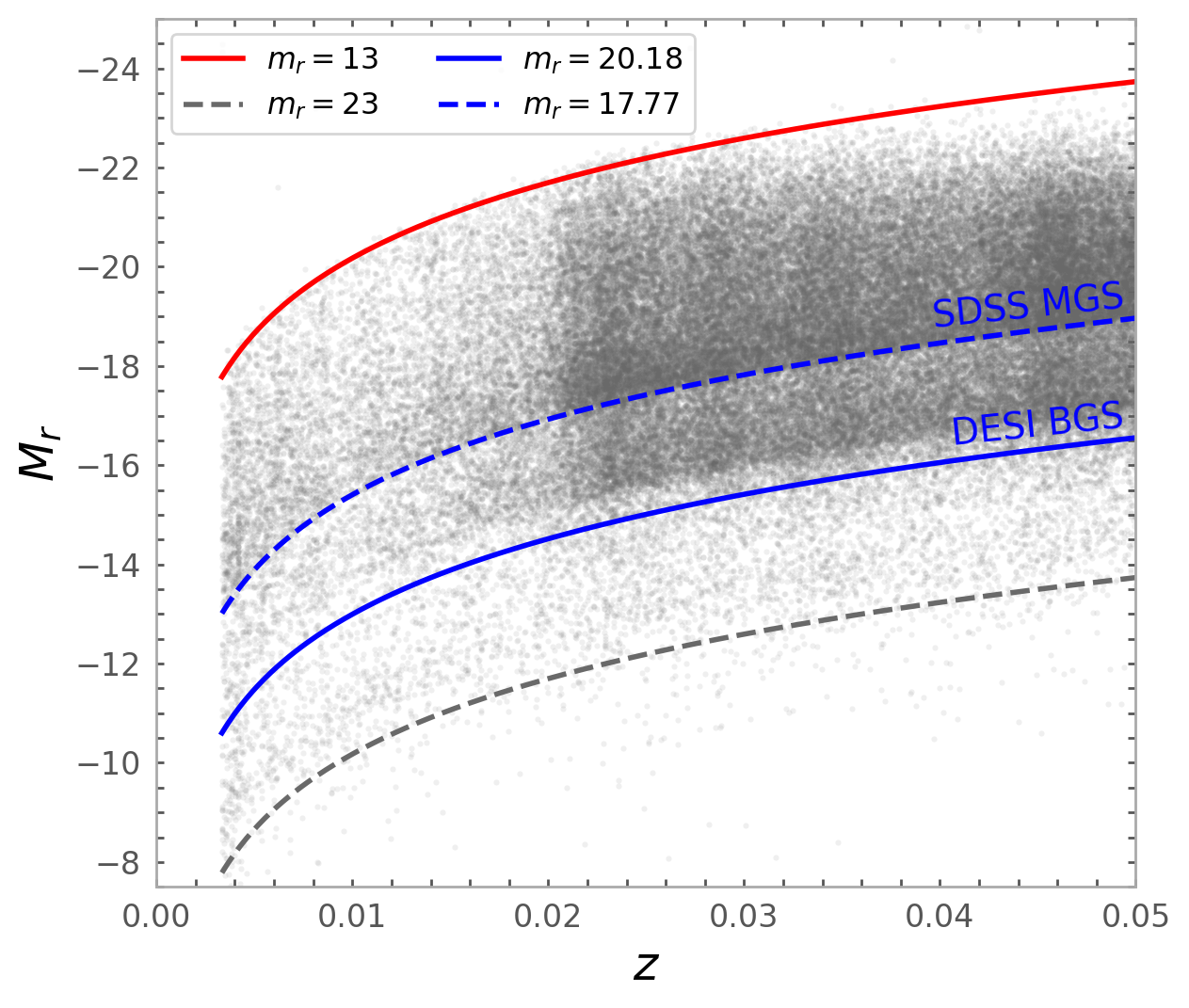}
    \caption{Rest-frame absolute $r$-band magnitude, $M_r$, as a function of redshift, $z$, for the full galaxy sample (grey points). The red and blue solid curves indicate the bright ($m_r=13$) and faint ($m_r=20.18$) apparent magnitude limits adopted for the $V_{\rm max}$ calculation, respectively. The blue and grey dashed curves mark the SDSS Main Galaxy Sample limit ($m_r=17.77$) and the approximate magnitude limit of the full sample ($m_r=23$).}
    \label{fig:Mr_z}
\end{figure}

\begin{figure}
    \centering
    \includegraphics[scale=0.5]{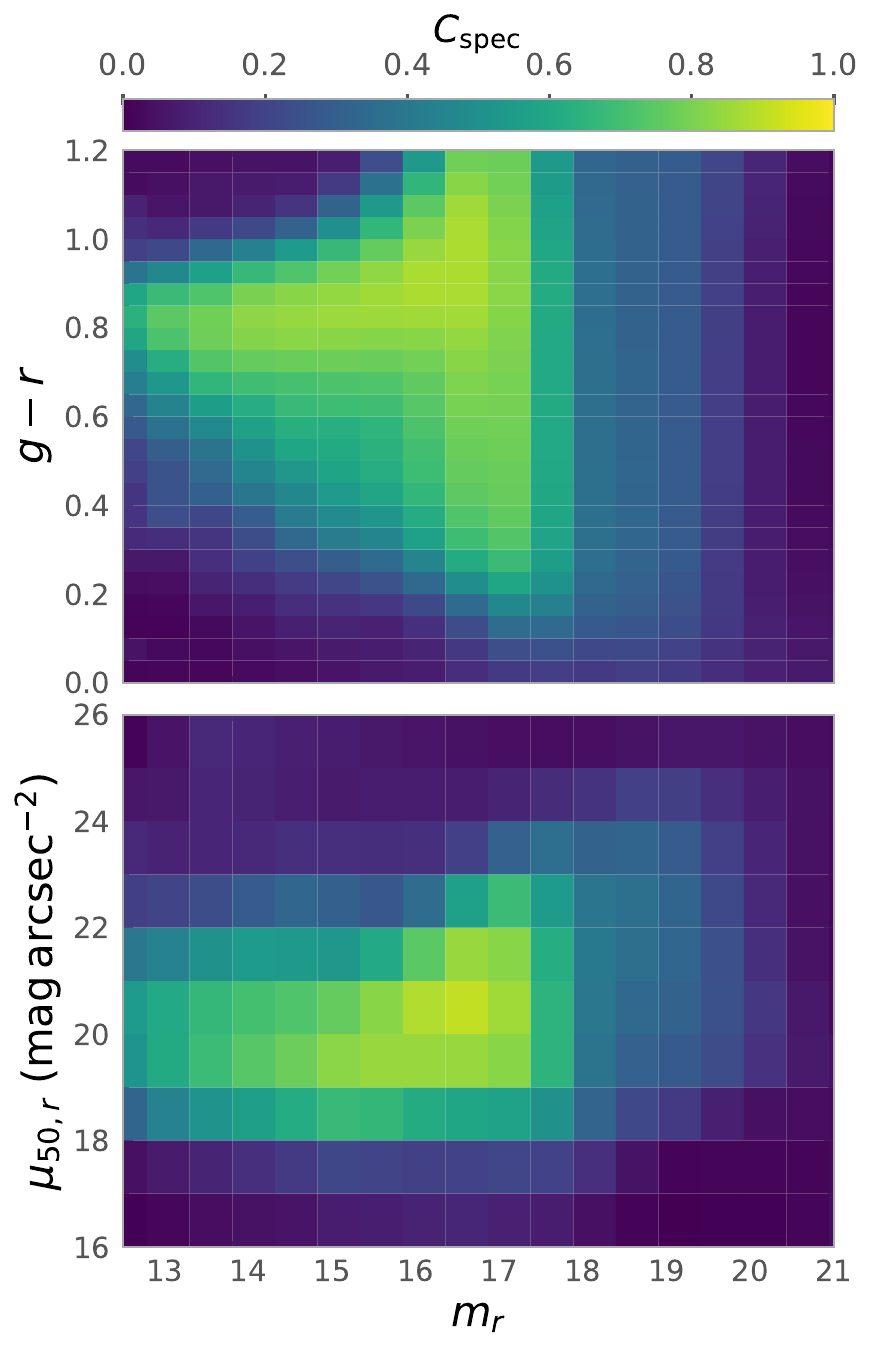}
    \caption{Spectroscopic completeness, $C_{\rm spec}(m_r,g-r,\mu_{50,r})$, projected onto the $(g-r)$--$m_r$ (top) and $\mu_{50,r}$--$m_r$ (bottom) planes. The colour scale represents the fraction of galaxies with spectroscopic redshifts relative to the photometric parent catalogue.}
    \label{fig:spec_comp}
\end{figure}

In this work, we restrict the parent catalogue to galaxies with heliocentric recessional velocities $v>1000$ km s$^{-1}$, redshifts $z < 0.05$, apparent magnitudes $m_r \leq 20.18$, and stellar masses $\log(M_\star/M_\odot)\geq7.0$. The lower velocity limit removes very nearby objects whose distances may be significantly affected by peculiar motions, while the redshift limit ensures reliable structural measurements given the angular resolution of the SDSS imaging. The adopted magnitude limit approximately corresponds to the faint limit of the DESI Bright Galaxy Survey \citep{Hahn2023}, as illustrated in Fig.~\ref{fig:Mr_z}. The stellar mass cut excludes the regime where the mass estimates are increasingly uncertain. The resulting parent sample contains 90\,631 galaxies and forms the basis for the subsequent sample selection and analyses.

Rest-frame magnitudes ($M_r$) and colours ($g-r$) were obtained by applying the analytical $K$-corrections of \citet{Chilingarian2010}. This correction removes the wavelength shift caused by cosmic redshift and allows galaxies observed at different redshifts to be compared in a consistent rest-frame reference system. These quantities were subsequently used to characterise the galaxy population and to evaluate the survey selection function.

Because the sample is magnitude-limited, galaxies of different luminosities are observable over different effective volumes. In particular, intrinsically faint galaxies can only be detected within a smaller volume than luminous galaxies, which would otherwise bias statistical measurements towards brighter systems. Conversely, the most luminous galaxies may be excluded at low redshifts by the bright-end magnitude limit of the survey. To account for both effects, we compute the $V_{\rm max}$ weight for each galaxy using the $K$-corrected apparent magnitude evolution with redshift. The adopted apparent-magnitude limits are illustrated in Fig.~\ref{fig:Mr_z}. For a given galaxy, we determine the maximum redshift $z_{\rm max}$ at which it remains brighter than the faint limit ($m_r=20.18$), and the minimum redshift $z_{\rm min}$ corresponding to the bright limit ($m_r=13$). We then define $w_{\rm Vmax}=V_{\rm survey}/V$, where $V_{\rm survey}$ is the survey volume corresponding to $z<0.05$. The accessible volume is then calculated as $V=V(z_{\max})-V(z_{\min})$, accounting for both apparent-magnitude limits.

Since not all galaxies in the photometric catalogue have spectroscopic redshifts, we additionally correct for spectroscopic incompleteness. Galaxies without spectroscopic redshifts are excluded from the final sample, but their statistical contribution is accounted for through the completeness correction. In particular, low-surface-brightness galaxies may be underrepresented in flux-limited surveys, potentially affecting the inferred abundance of low-mass galaxies (e.g. \citealt{Blanton2005}). To account for this dependence, we estimate the spectroscopic completeness function $C_{\rm spec}(m_r,g-r,\mu_{50,r})$ as the ratio of the spectroscopic ($N_{\rm spec}$) to photometric ($N_{\rm phot}$) galaxy counts in 3D bins, after applying mild Gaussian smoothing ($\sigma=0.6$) to both count distributions in order to reduce statistical fluctuations. The corresponding weight for each galaxy is defined as $w_{\rm spec}=1/C_{\rm spec}(m_r,g-r,\mu_{50,r})$.

Figure~\ref{fig:spec_comp} shows the spectroscopic completeness projected onto the colour--magnitude and surface-brightness--magnitude planes. The completeness depends primarily on apparent magnitude, with additional variations associated with galaxy colour and surface brightness. This behaviour is expected, as the majority of the spectroscopic data used in this work are drawn from the SDSS-DR16 survey, whose spectroscopic target selection becomes increasingly incomplete at fainter magnitudes. The spectroscopic completeness peaks at approximately 76\% near $m_r\simeq 17$, before declining to $\simeq 44\%$ at $m_r\simeq 18$ and $\simeq 15\%$ at $m_r\simeq 20$. At fixed apparent magnitude, the completeness also decreases towards lower surface brightness, particularly for galaxies with $\mu_{50,r}\gtrsim23$--24~mag\,arcsec$^{-2}$. For instance, at $m_r\simeq 18$, it decreases from approximately 45\% at $\mu_{50,r}\simeq 22$ to 9\% at $\mu_{50,r}\simeq 25$.

Finally, the statistical weight is
\begin{equation}
w = w_{\rm Vmax}\times w_{\rm spec}.
\label{eq:weight}
\end{equation}
In the following analysis, all galaxy-level red fractions and binned statistics are computed using the total weight $w$. We further examine the robustness of our results to stellar mass and photometric surface-brightness incompleteness in Appendix~\ref{app:completeness}.

\subsection{Galaxy properties} \label{subsec:pro}

In this section, we describe the galaxy properties used throughout this work: stellar mass, galaxy structure characterised by a mass-normalised size percentile, and local environment characterised by the local galaxy overdensity.

\subsubsection{Stellar mass}

Stellar masses were estimated by combining the rest-frame $g-r$ colour with the $r$-band luminosity through the mass-to-light ratio--colour relation of \citet{Roediger2015}. Optical colour-based stellar mass-to-light ratio estimates have been extensively tested against stellar masses derived from full spectral energy distribution fitting and spectroscopic analyses, demonstrating that this approach provides reliable stellar masses for large galaxy surveys \citep[e.g.][]{Bell2003,Taylor2011,Roediger2015}.

These comparisons indicate typical statistical uncertainties of $\sim0.1$--$0.2$ dex, while systematic differences can also arise from the adopted stellar population models and mass-to-light ratio calibrations \citep[e.g.][]{Roediger2015,RodriguezPuebla2020}. Nevertheless, these uncertainties are relatively small compared to the broad stellar mass range explored in this work ($7\leq\log(M_\star/M_\odot)\leq12$), making the estimated stellar masses adequate for investigating statistical trends in the galaxy population.

\subsubsection{Size percentile} \label{subsec:Psize}

Because galaxy size is strongly correlated with stellar mass, the direct use of galaxy size may obscure structural differences that are independent of stellar mass. At fixed stellar mass, galaxy size remains statistically linked to galaxy structure, with more compact galaxies generally being bulge-dominated, whereas more extended galaxies are more commonly disc-dominated \citep[e.g.][]{Shen2003}. We therefore characterise galaxy structure using a mass-normalised size parameter to isolate structural information beyond the global mass--size relation. Specifically, we rank galaxies by their SDSS $r$-band Petrosian half-light radius, $R_{50}$, within a stellar mass interval of width $\Delta\log(M_\star/M_\odot)=0.15$ centred on each galaxy, from the most compact to the most extended systems. We then assign to each galaxy a size percentile, $P_{\rm size}$, ranging from 0 to $100\%$ according to its position within the corresponding size distribution. 

By construction, $P_{\rm size}$ measures the relative compactness of a galaxy at fixed stellar mass, with lower values corresponding to more compact galaxies and higher values to more extended systems. This parameter therefore allows us to investigate structural effects on galaxy quenching while minimising the influence of the global mass--size relation. Similar approaches have been adopted in previous studies through the use of size residuals or mass-normalised structural parameters \citep[e.g.][]{Omand2014,Woo2015,Barro2017,Bluck2020}. The percentile-based approach provides a non-parametric measure of galaxy compactness while spanning the same dynamic range at every stellar mass, thereby enabling direct comparisons of structural properties across the full stellar mass range and facilitating a consistent characterisation of the quenching transition. 
The statistical stability of the size percentile and the sensitivity of our results to alternative size estimators are assessed in Appendix~\ref{app:Psize}.

\subsubsection{Environmental characterisation}

We characterise the local environment of galaxies using the local galaxy density ($\Sigma_{\rm g}$). Following \citet{Zarattini2025}, $\Sigma_{\rm g}$ is estimated using the projected distance to the fifth nearest neighbour within a velocity interval of $\pm3000$ km s$^{-1}$.

Because the SDSS-DR16+DESI-DR1 spectroscopic sample is not fully complete, densities derived using only spectroscopic information would systematically underestimate the true local density. To mitigate this effect, we apply a photometric correction assuming that galaxies without spectroscopic redshifts trace the same underlying density field as those with spectroscopic measurements. Specifically, we count galaxies without spectroscopic redshifts within the projected area enclosed by the fifth spectroscopic neighbour and then assume that these galaxies contribute to the local density in the same proportion as those with spectroscopic redshifts. This additional contribution is included in the final estimate of $\Sigma_{\rm g}$.

Finally, we define the local overdensity as
\begin{equation}
\delta =
\frac{\Sigma_{\rm g}-\langle\Sigma_{\rm g}\rangle}
{\langle\Sigma_{\rm g}\rangle},
\end{equation}
where $\langle\Sigma_{\rm g}\rangle$ is the mean local galaxy density within the corresponding redshift bin of width $\Delta z=0.005$ \citep[see][]{Zarattini2025}. This normalisation mitigates variations in the mean observed galaxy density across redshift, enabling the characterisation of the local environment relative to the mean density at each redshift. 

In addition, we assess the robustness of our results using mass-normalised environment percentiles, $P_{\rm env}$, derived from the original overdensity and from two alternative density-defining populations. Our findings essentially remain unchanged under these alternative environmental definitions (see Appendix~\ref{aap:Penv}).

\subsection{Red and blue galaxy classification}

\begin{figure}
    \centering
    \includegraphics[scale=0.48]{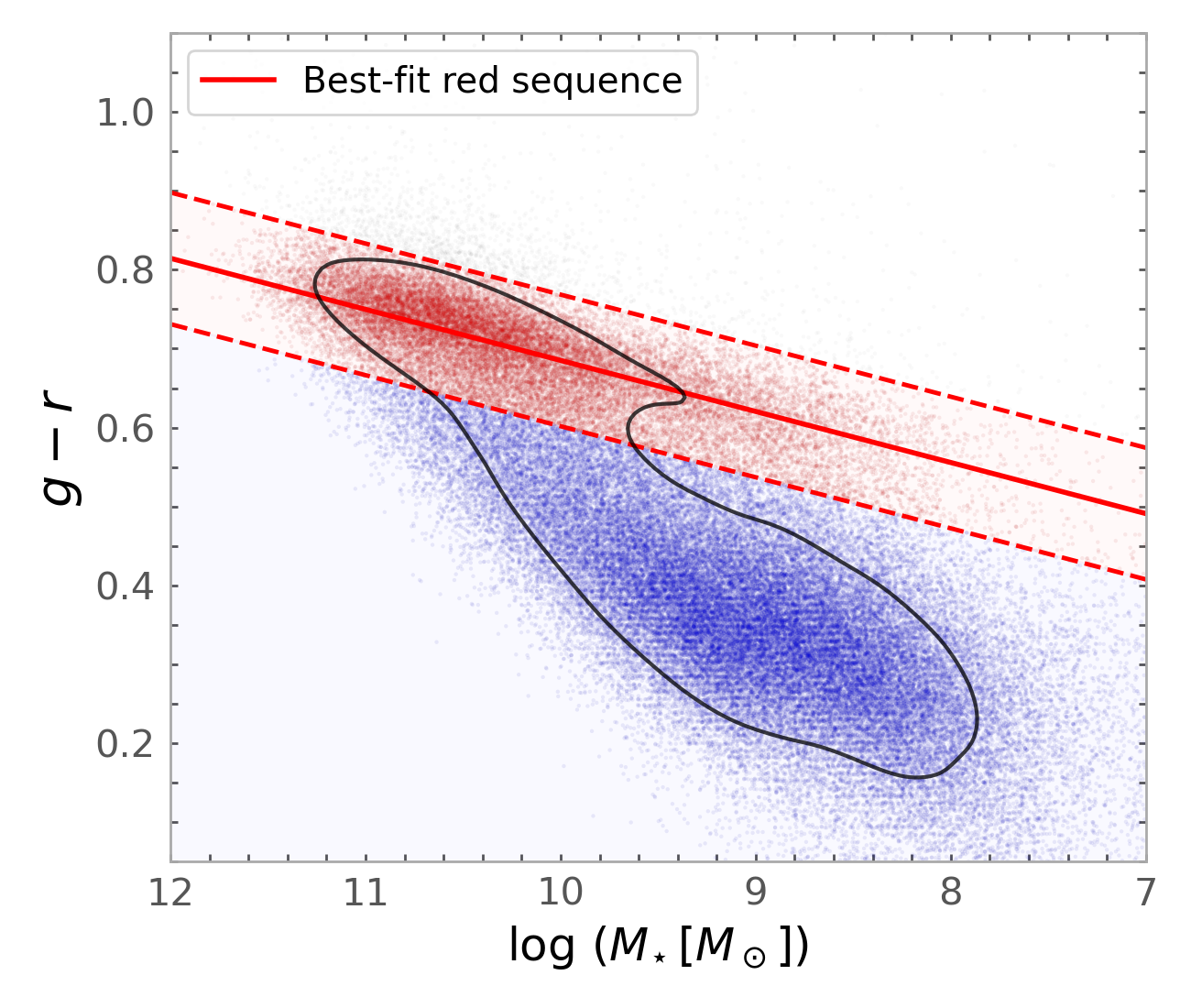} 
    \caption{Rest-frame colour--stellar mass diagram of the galaxy sample. The solid red line shows the best-fitting red-sequence relation, and the dashed lines show the $\pm2\sigma_{\rm RS}$ envelope around the fit. Galaxies within the envelope are classified as red galaxies (red points), while galaxies below the lower boundary are classified as blue galaxies (blue points). The black contour shows the highest-density region enclosing 68.3\% of the galaxies.} 
    \label{fig:mass_color}
\end{figure}

The rest-frame colour--stellar mass diagram of the galaxy sample is shown in Fig.~\ref{fig:mass_color}. To distinguish red and blue galaxies, we identify the red sequence by fitting a linear relation to the locus occupied by red galaxies in the $(g-r)$--$\log(M_\star/M_\odot)$ plane. The fit was performed iteratively using a sigma-clipping procedure to minimise contamination from the blue cloud and obtain a robust estimate of the red-sequence ridge line.
The resulting best-fitting relation is
\begin{equation}
(g-r)_{\rm RS}=0.065\times\log(M_\star/M_\odot)+0.038,
\end{equation}
with a scatter of $\sigma_{\rm RS}=0.042$. The fitted red sequence and its $\pm2\sigma_{\rm RS}$ envelope are shown in Fig.~\ref{fig:mass_color}.

Objects located within $\pm2\sigma_{\rm RS}$ of the red sequence were classified as red galaxies, galaxies lying more than $2\sigma_{\rm RS}$ below the relation were classified as blue galaxies, and those lying more than $2\sigma_{\rm RS}$ above the fitted red sequence were excluded from the subsequent analysis. This criterion provides a clean separation between the red-sequence and blue galaxy populations while excluding outliers with extremely red colours. The resulting working sample contains 25\,918 red galaxies and 62\,832 blue galaxies (88\,750 galaxies in total). In the following analysis, the red fraction is defined as the weighted fraction of galaxies classified as red within each region of parameter space. We verified that modest variations to the adopted range of red-sequence galaxies do not affect the results presented in this work.

\subsection{Three-dimensional red fraction map construction}

To investigate galaxy quenching in the 3D parameter space defined by $\left(\log(M_\star/M_\odot), P_{\rm size}, \log(1+\delta)\right)$, we construct a regular grid with centres spanning $7 < \log(M_\star/M_\odot) < 12$, $0\leq P_{\rm size}\leq 100\%$, and $-1.5 < \log(1+\delta) < 3.0$. The grid spacing is $\Delta\log(M_\star/M_\odot)=0.08$, $\Delta P_{\rm size}=1.5\%$, and $\Delta\log(1+\delta)=0.08$. For each grid point, we estimate the local red galaxy fraction using a moving-box approach. Galaxies are selected within a three-dimensional window centred on the grid position with widths $\Delta\log(M_\star/M_\odot)=0.4$, $\Delta P_{\rm size}=8\%$, and $\Delta\log(1+\delta)=0.4$. The adopted grid spacing and window sizes were chosen as a compromise between resolution in parameter space and statistical robustness. We verified that moderate variations around these values do not affect the results of this work.

The red galaxy fraction is then computed as 
\begin{equation}
f_{\rm red}=\frac{\sum_i w_i R_i}{\sum_i w_i},
\end{equation}
where $R_i=1$ for red galaxies and $R_i=0$ for blue galaxies, and $w_i$ denotes the statistical weight defined in Sect.~\ref{subsec:weight}. 
To assess the statistical reliability of each cell, in addition to the number of galaxies ($N$), we compute the effective number of galaxies, 
\begin{equation}
N_{\rm eff}=\frac{\left(\sum_i w_i\right)^2}{\sum_i w_i^2}.
\end{equation}
This quantity corresponds to the number of equally weighted galaxies that would provide the same statistical precision as the weighted sample. In the absence of weighting, $N_{\rm eff}$ reduces to the actual number of galaxies in the bin, while variations in the galaxy weights decrease $N_{\rm eff}$, reflecting the corresponding loss of statistical information. The effective number of galaxies therefore provides a more meaningful measure of the statistical reliability of each grid cell than the simple galaxy count. Only grid cells with at least 20 galaxies and an effective-to-total ratio of $N_{\rm eff}/N\geq0.25$ were retained for the subsequent analysis, ensuring both sufficient statistical information and adequate sampling of the underlying galaxy population.

This procedure yields a smooth estimate of the red galaxy fraction as a function of stellar mass, compactness, and local environment, $f_{\rm red}(\log M_\star,P_{\rm size},\log(1+\delta))$, which is used throughout the following analysis.

\section{Results} \label{sec:result}

In this section, we use the three-dimensional red fraction distribution to investigate the relative roles of stellar mass, compactness traced by the size percentile, and environment quantified by the local overdensity in galaxy quenching. We first quantify the relative importance of these three parameters, then derive the corresponding quenching efficiencies, and finally test whether the observed distribution can be reproduced under the assumption that the three quenching channels operate independently.

\subsection{Observed three-dimensional red fraction distribution} \label{subsec:fred}

\begin{figure*}
    \centering
    \includegraphics[height=0.32\textheight]{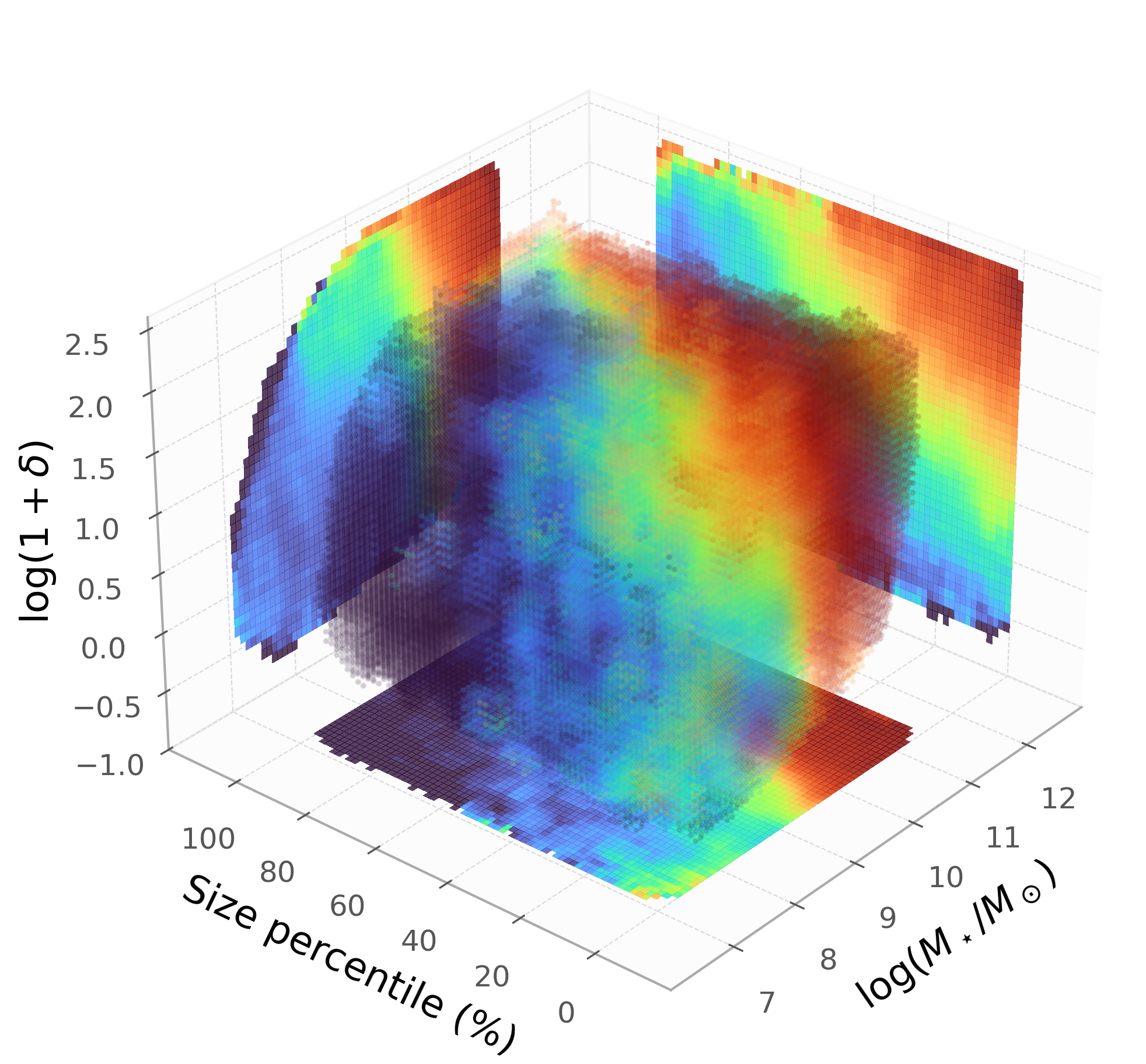}
    \includegraphics[height=0.32\textheight]{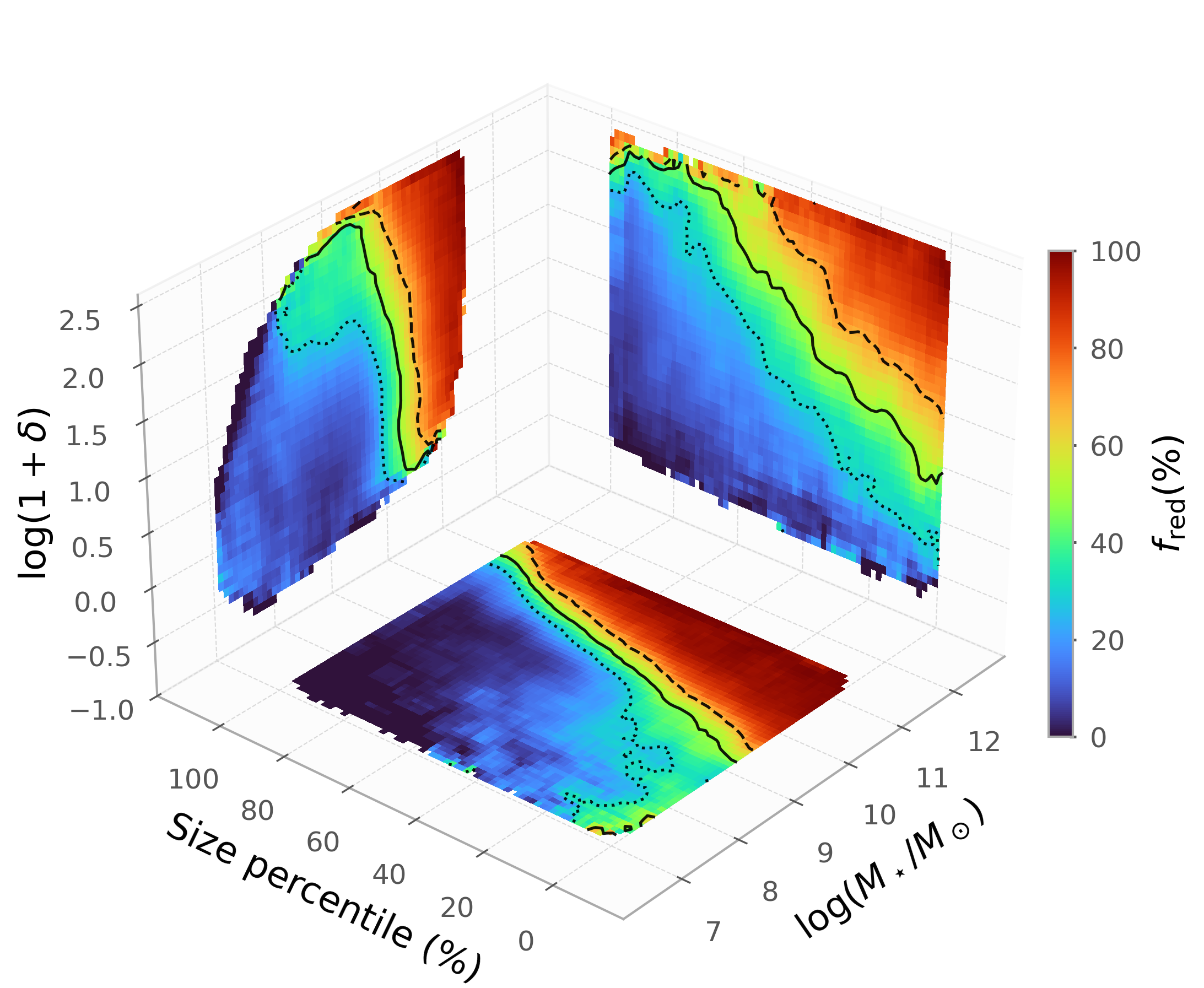}
    \caption{The red galaxy fraction, $f_{\rm red}$, in the 3D parameter space defined by stellar mass, size percentile, and local overdensity. The coloured surfaces on the coordinate planes show the projections onto the stellar mass--size percentile, stellar mass--environment, and size percentile--environment planes. In the right panel, black contours mark $f_{\rm red}=30\%$, $50\%$, and $70\%$, shown as dotted, solid, and dashed lines, respectively.} 
    \label{fig:fred3d}
\end{figure*}

\begin{figure*}
    \centering
    \includegraphics[scale=0.445]{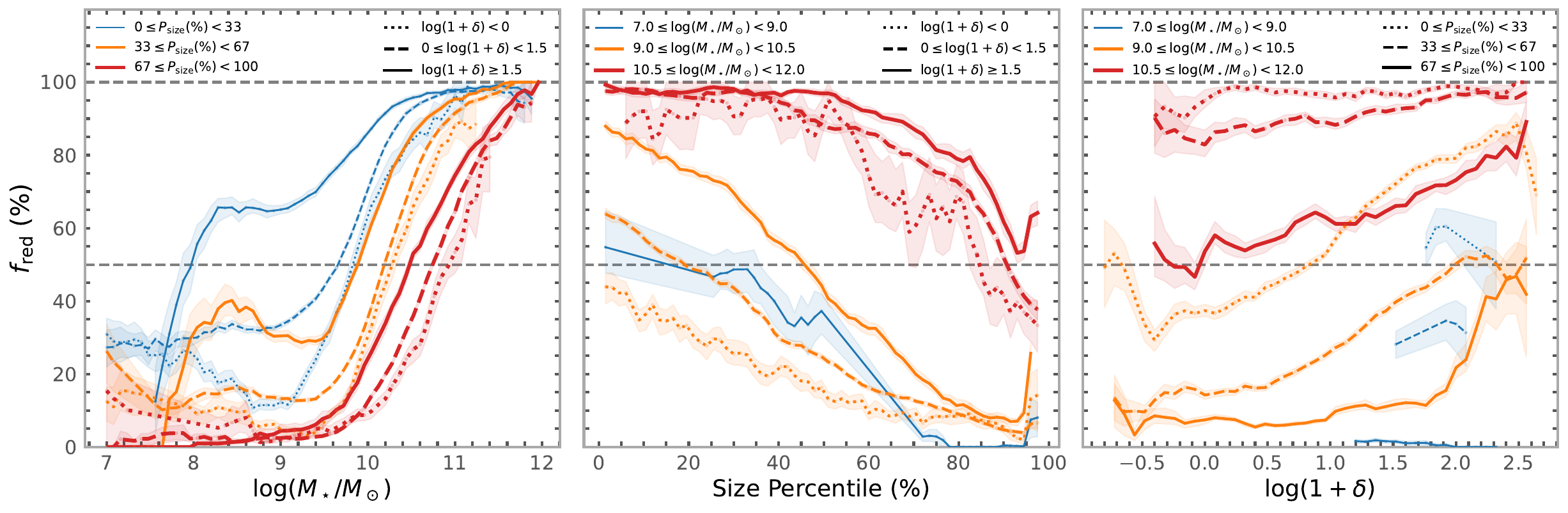}
    \caption{Dependence of the red galaxy fraction on stellar mass, size percentile and local overdensity. In each panel, galaxies are divided into three bins for each of the remaining two parameters, indicated by different colours and line styles. The curves show the weighted mean red fraction computed within sliding windows, and the shaded regions indicate the $16$th--$84$th percentile range estimated from 1000 bootstrap resamples. Horizontal dashed lines mark $f_{\rm red}=50\%$ and $100\%$.}
    \label{fig:fred_1d} 
\end{figure*}

Figure~\ref{fig:fred3d} presents the observed red galaxy fraction, $f_{\rm red}$, in the 3D parameter space defined by stellar mass, size percentile, and local overdensity, together with its projections onto the three coordinate planes and contours of constant red fraction. The red fraction exhibits a smooth and continuous distribution across the explored parameter space, revealing clear dependencies on each of the three parameters.

To investigate these dependencies in greater detail, Fig.~\ref{fig:fred_1d} shows one-dimensional slices of the red galaxy fraction as a function of stellar mass, size percentile, and local overdensity. In each panel, the dependence on one parameter is shown for three different intervals of the other two, allowing the influence of each parameter to be examined while controlling for the remaining two.

Figures \ref{fig:fred3d} and \ref{fig:fred_1d} show a strong variation along the stellar mass axis. At fixed size percentile and local overdensity, the red fraction increases systematically with stellar mass. Low-mass galaxies ($\log(M_\star/M_\odot)\lesssim9$) are predominantly blue over most of the parameter space, whereas massive galaxies ($\log(M_\star/M_\odot)\gtrsim10.5$) are largely dominated by red systems. The stellar mass at which the red galaxy fraction reaches 50\%, hereafter $M_{50}$, is not universal but depends strongly on both size percentile and local overdensity (see also Fig.~\ref{fig:M50}). The value of $M_{50}$ decreases systematically from $\log(M_{50}/M_\odot)\sim10.5$ for extended galaxies ($P_{\rm size}>67\%$) in low-density environments to $\log(M_{50}/M_\odot)\sim8.5$ for compact galaxies ($P_{\rm size}<33\%$) residing in high-density environments ($\log(1+\delta)>1.5$). This demonstrates that compactness and local environment shift the characteristic stellar mass scale at which galaxies become predominantly quenched. The strong increase in the red galaxy fraction with stellar mass is consistent with the well-established dependence of galaxy quenching on stellar mass and indicates that stellar mass is the primary driver of the transition from star-forming to quiescent galaxies \citep[e.g.][]{Peng2010,Wang2018,Bluck2020}.

A clear dependence is also observed on compactness. Figures~\ref{fig:fred3d} and \ref{fig:fred_1d} show that, at fixed stellar mass and local overdensity, compact galaxies (low $P_{\rm size}$) systematically exhibit higher red fractions than more extended galaxies (high $P_{\rm size}$). This behaviour is particularly pronounced in the intermediate- and low-mass regimes, where the red fraction varies strongly along the size-percentile axis, especially in relatively dense environments. The dependence of the red galaxy fraction on compactness varies systematically with stellar mass. At the highest stellar masses ($\log(M_\star/M_\odot)\geq10.5$), the red fraction is already high over most of the explored parameter space and only the most extended galaxies ($P_{\rm size}\gtrsim50\%$) exhibit a significant decrease in the quenched fraction. In this regime, the environment plays only a secondary role, slightly modulating the red fraction among the most extended systems. 

The strongest dependence on compactness is found in the intermediate-mass regime ($9\leq\log(M_\star/M_\odot)<10.5$), where compact galaxies are predominantly quenched over a broad range of environments, whereas extended galaxies remain largely star-forming. This demonstrates that compactness is the dominant parameter controlling the quenching probability in this mass range. The higher red fractions observed in denser environments further indicate that the environment provides an additional enhancement to quenching among compact galaxies. 
For low-mass galaxies ($7\leq\log(M_\star/M_\odot)<9$), the dependence on compactness remains evident, with compact systems exhibiting significantly larger red fractions than extended galaxies. 

The size percentile at which the red galaxy fraction reaches 50\%, hereafter $P_{50}$, is, similarly to the characteristic quenching mass, not universal but depends on both stellar mass and local environment. As illustrated in the central panel of Fig.~\ref{fig:fred_1d}, the value of $P_{50}$ increases from approximately $20\%$ for low- and intermediate-mass galaxies to about $90\%$ for the most massive systems, demonstrating that stellar mass and environment shift the characteristic structural scale at which galaxies become predominantly quenched.

A clear dependence of the red galaxy fraction on local environment is also observed. In general, at fixed stellar mass and size percentile, galaxies residing in denser environments exhibit larger red fractions than those in low-density regions (Figures~\ref{fig:fred3d} and \ref{fig:fred_1d}). However, this general environmental dependence is far from universal and varies systematically with both stellar mass and compactness. For the most massive galaxies ($\log(M_\star/M_\odot)\geq10.5$), a clear environmental trend is only observed among the most extended systems ($P_{\rm size}\gtrsim67\%$), while compact galaxies remain predominantly quenched almost independently of environment. At intermediate stellar masses ($9\leq\log(M_\star/M_\odot)<10.5$), the environmental dependence becomes much stronger, although it is again largely confined to relatively compact galaxies ($P_{\rm size}\lesssim67\%$). In contrast, extended galaxies remain predominantly star-forming even in the highest-density environments explored in this work. These results demonstrate that environmental quenching is not universal but depends strongly on the structural state of the galaxy. For the low-mass regime ($7\leq\log(M_\star/M_\odot)<9$), the dependence on environment is considerably weaker. The majority of galaxies remain blue throughout the explored density range, although the few quenched systems are preferentially compact and located in relatively dense environments. Again, the interpretation of this trend is hindered by the observational incompleteness affecting low-mass galaxies in the highest-density regions.

Unlike the characteristic stellar mass ($M_{50}$) and size percentile ($P_{50}$), the characteristic overdensity at which the red galaxy fraction reaches 50\% ($\delta_{50}$) can only be defined for a limited subset of the galaxy population. In most combinations of stellar mass and size percentile, the red fraction remains either consistently above or below 50\% over the full range of environments explored. This behaviour further demonstrates that local environment alone does not define a universal quenching threshold, but instead acts by modulating the effects of stellar mass and galaxy structure.

These results demonstrate that galaxy quenching cannot be described by stellar mass, compactness, or local environment alone. Instead, the observed red galaxy fraction occupies a genuinely 3D parameter space in which the characteristic stellar mass, structural, and environmental scales associated with quenching depend on one another.

\subsection{Relative importance of stellar mass, structure, and environment} \label{subsec:importance}

To quantify the relative importance of stellar mass, compactness, and local environment in shaping the observed red fraction distribution, we employed four complementary statistical approaches: variance decomposition, Random Forest regression \citep{Breiman2001}, permutation importance, and SHapley Additive exPlanations (SHAP; \citealt{Lundberg2017}). For the variance decomposition analysis, we computed the fraction of the variance in $f_{\rm red}$ explained by each parameter using the coefficient of determination, $R^2$, obtained by predicting the observed red fraction from the weighted mean relation with the corresponding parameter,
\begin{equation}
R^2=1-\frac{\sum_i w_i\left(f_{{\rm red},i}-\hat f_{{\rm red},i}\right)^2}
{\sum_i w_i\left(f_{{\rm red},i}-\bar f_{\rm red}\right)^2},
\end{equation}
where $\bar f_{\rm red}$ is the weighted mean red fraction of the full sample, and $\hat f_{{\rm red},i}$ is the red fraction predicted from the weighted mean relation with the parameter under consideration.

Random Forest importance was derived using the impurity-based feature importance implemented in the \texttt{scikit-learn} package, which quantifies the relative importance of each parameter for predicting the observed red fraction across the ensemble of decision trees \citep{Pedregosa2011}.
Permutation importance was estimated from the decrease in Random Forest predictive performance after randomly permuting the values of a given parameter. Specifically, predictive performance was quantified using the coefficient of determination, with $PI_j=R^2_{\rm original}-R^2_{{\rm perm},j}$, where $R^2_{\rm original}$ and $R^2_{{\rm perm},j}$ denote the model performance before and after permuting parameter $j$, respectively.
SHAP values were used to estimate the contribution of each parameter to the Random Forest prediction. The predicted red fraction for a given grid cell can be decomposed as $f_{\rm pred}=f_0+\sum_j \phi_j$, where $f_0$ is the mean model prediction and $\phi_j$ is the SHAP value associated with one of the three input parameters: $\log M_\star$, $P_{\rm size}$, and $\log(1+\delta)$. The SHAP value represents the average marginal contribution of a parameter to the prediction over all possible combinations of the input parameters. Global parameter importance was quantified by the mean absolute SHAP value, $\langle |\phi_j| \rangle$, averaged over all cells.

\begin{table}
\setlength{\tabcolsep}{4.5pt} 
\renewcommand{\arraystretch}{1.2}
\caption{Relative importance of stellar mass, size percentile, and local environment estimated using different statistical methods.}
\label{tab:importance}
\centering
\begin{tabular}{lccc}
\hline
Method & $\log M_\star$ & $P_{\rm size}$ & $\log(1+\delta)$ \\
\hline
$R^2$ analysis       & 0.572$\pm$0.002 & 0.289$\pm$0.003 & 0.225$\pm$0.002 \\
Random Forest        & 0.582$\pm$0.003 & 0.316$\pm$0.003 & 0.102$\pm$0.002 \\
Permutation          & 1.300$\pm$0.011 & 0.724$\pm$0.006 & 0.226$\pm$0.003 \\
SHAP                 & 0.227$\pm$0.005 & 0.160$\pm$0.003 & 0.068$\pm$0.002 \\
\hline
\end{tabular}
\tablefoot{Uncertainties were estimated from bootstrap resampling ($R^2$), tree-to-tree scatter (Random Forest), repeated permutations (Permutation), and standard errors of mean absolute SHAP values, respectively.}
\setlength{\tabcolsep}{4.5pt} 
\end{table}

Despite their different underlying assumptions and statistical definitions, all four approaches yield a consistent ranking of parameter importance, identifying stellar mass as the dominant predictor of the red galaxy fraction, followed by size percentile and local overdensity (Table~\ref{tab:importance}). Across all methods, stellar mass emerges as the dominant predictor of the red galaxy fraction, accounting for approximately 50--60$\%$ of the total variance and exhibiting the largest importance scores in all machine-learning analyses. Galaxy structure, as quantified by the size percentile, is consistently identified as the second most important parameter, contributing roughly 25--35\%. In contrast, local environment contributes only about 10--20\%, significantly less than the other two parameters, although its effect remains statistically significant across all methods. The agreement among these independent approaches demonstrates that the observed ranking is robust and not driven by the specific assumptions of any individual statistical technique.

Additional insight is provided by the variance decomposition analysis. We find that stellar mass and the size percentile together explain more than 91\% of the observed variation in the 3D red fraction distribution ($R^2=0.912\pm0.001$). By comparison, stellar mass and local environment together explain about 65\% of the variation ($R^2=0.652\pm0.002$), while size percentile and local environment explain only about 50\% ($R^2=0.497\pm0.002$). These results indicate that most of the information contained in the full 3D distribution is already captured by the combined dependence on stellar mass and galaxy structure, whereas the inclusion of environment alone cannot reproduce the observed trends with comparable accuracy.

\subsection{Three-dimensional quenching efficiencies}

\begin{figure*}[!htbp]
    \centering
    \includegraphics[height=0.32\textheight]{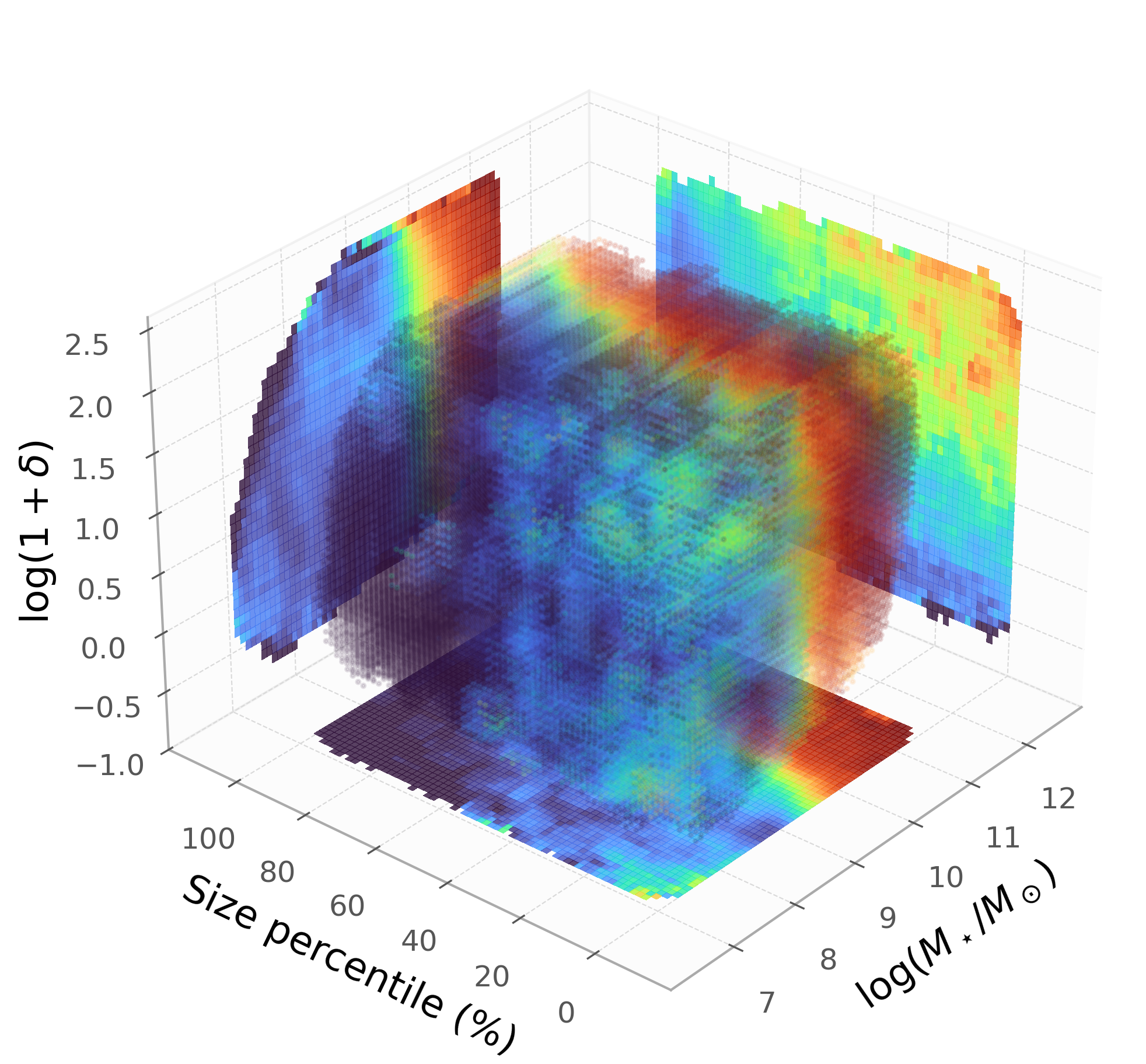}
    \includegraphics[height=0.32\textheight]{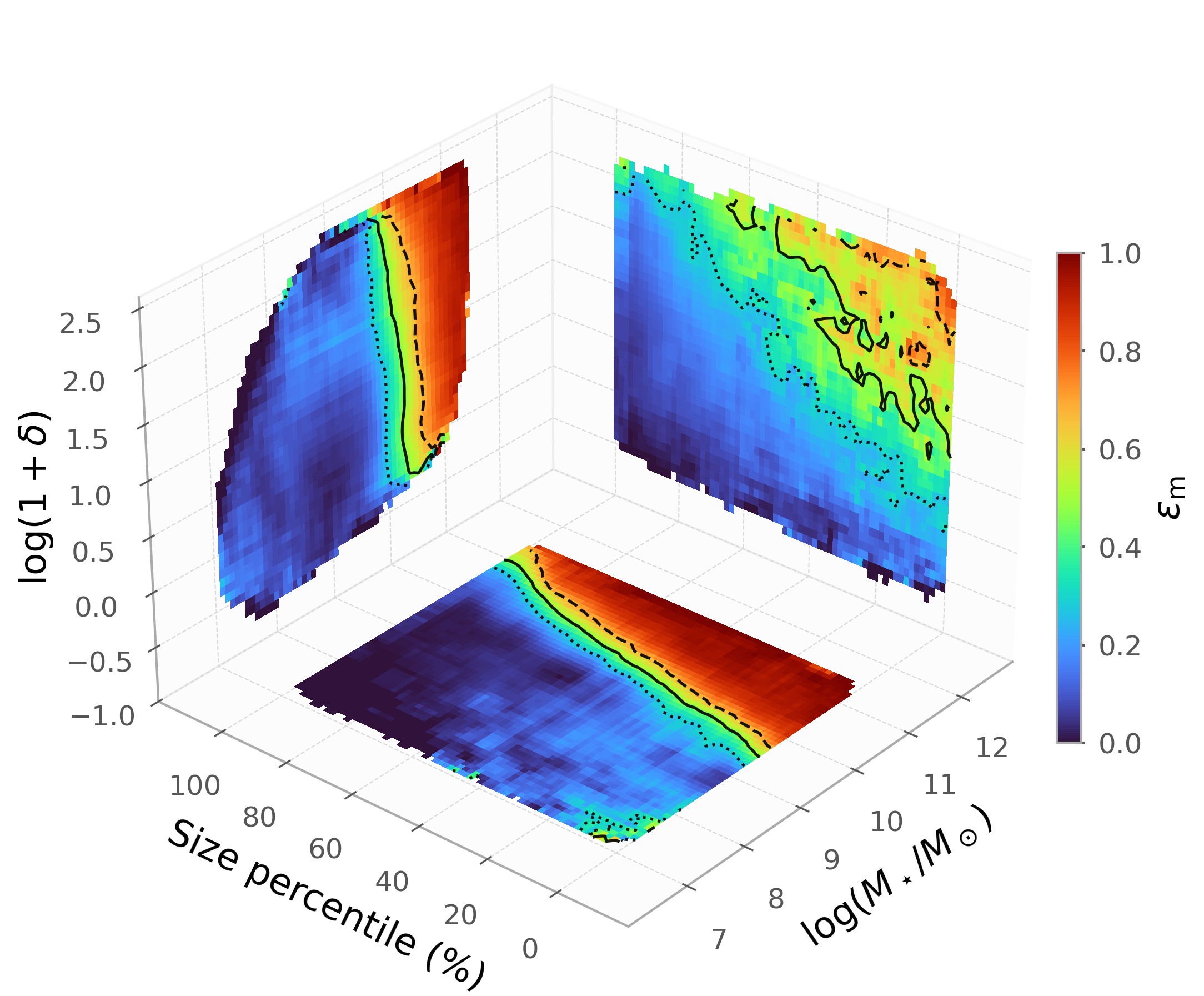}
    \includegraphics[height=0.32\textheight]{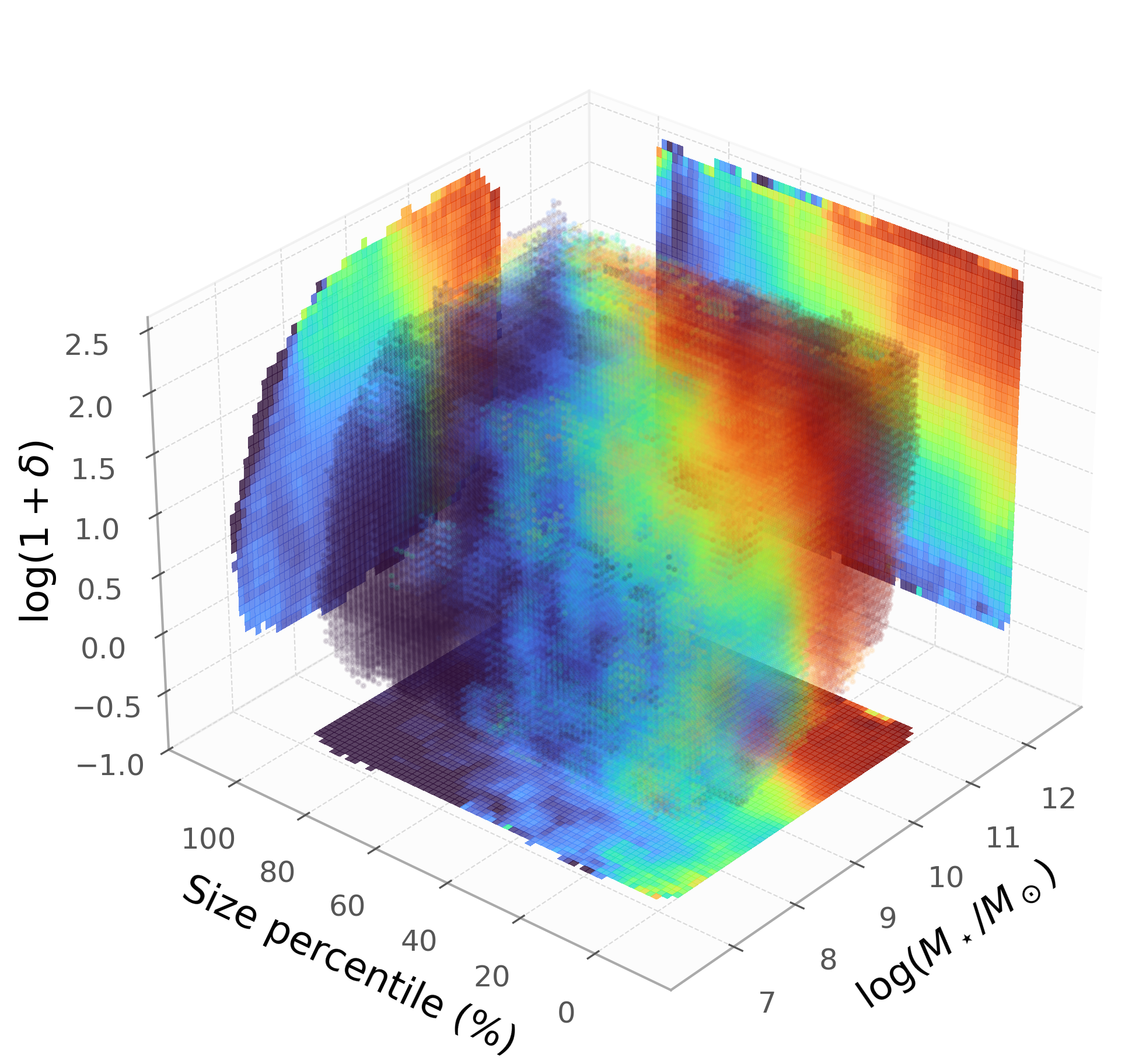}
    \includegraphics[height=0.32\textheight]{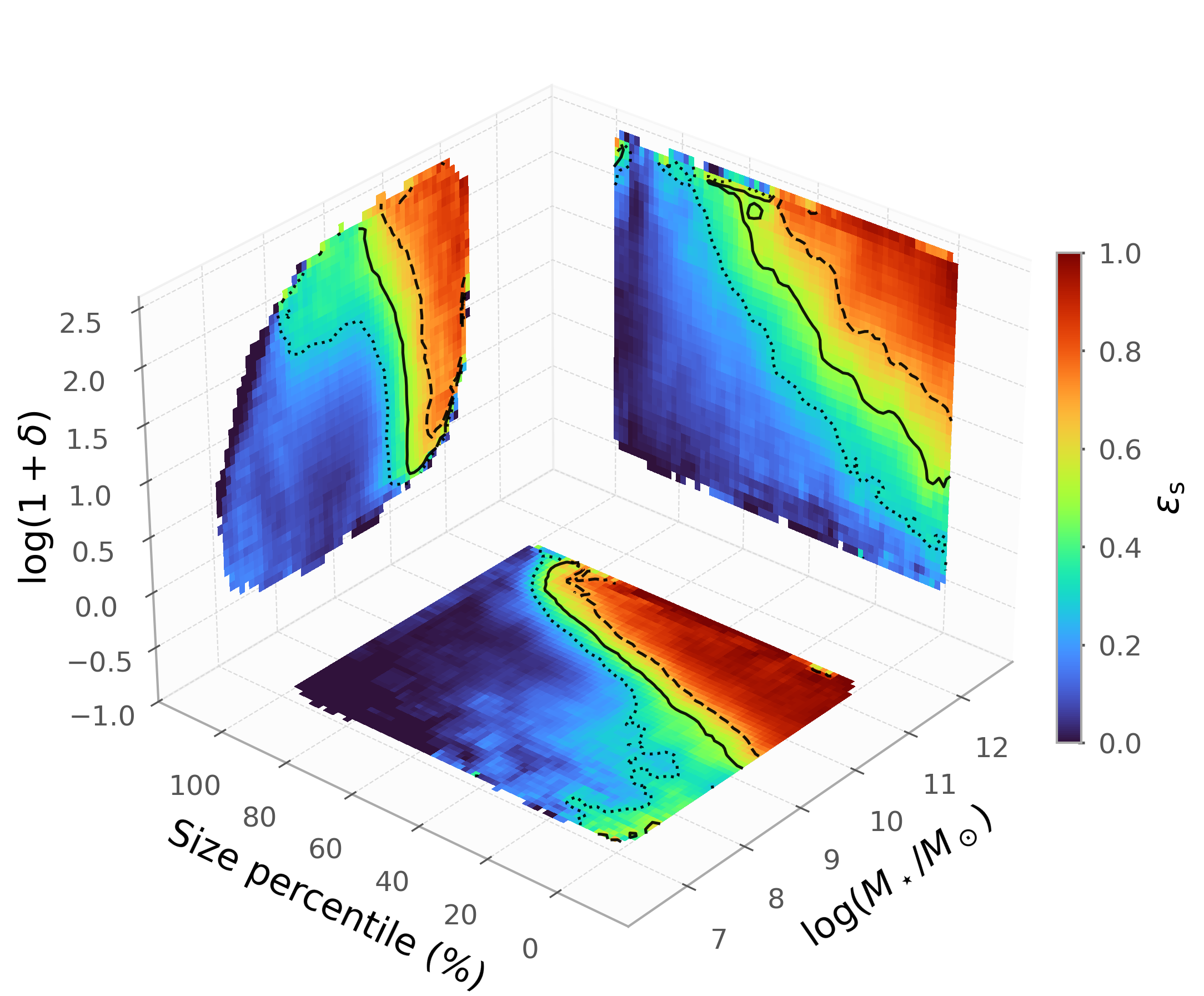}
    \includegraphics[height=0.32\textheight]{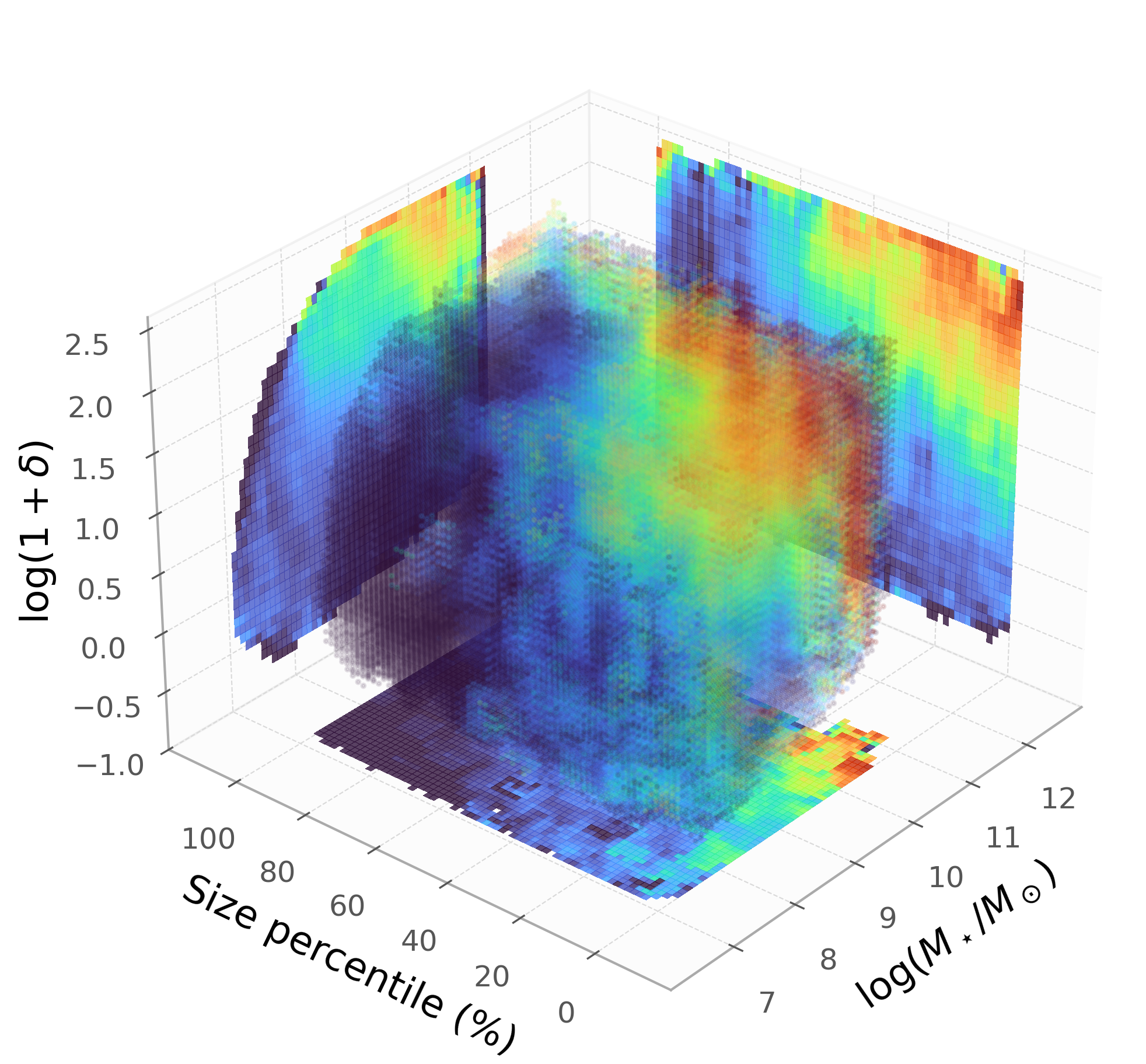}
    \includegraphics[height=0.32\textheight]{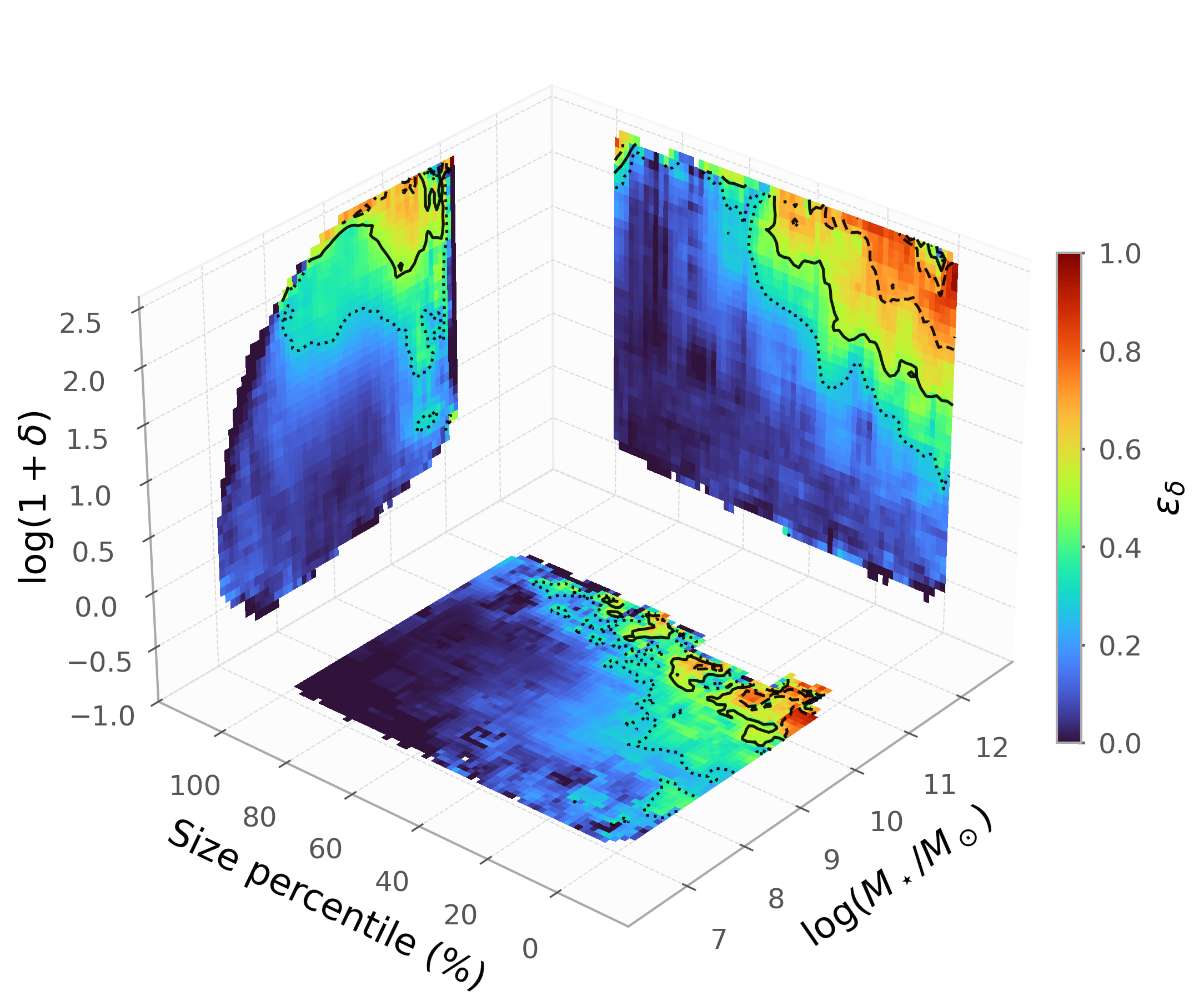}
    \caption{Three-dimensional distributions of the mass ($\epsilon_m$, top), structural ($\epsilon_s$, middle), and environmental ($\epsilon_\delta$, bottom) quenching efficiencies as a function of stellar mass, size percentile, and local overdensity. The visualisation follows the style of Figure~\ref{fig:fred3d}.} 
    \label{fig:eff}
\end{figure*}

The 3D red fraction map described in the previous section provides the observed distribution of red galaxies as a function of stellar mass, structure, and environment. To investigate the relative contribution of these three dimensions to the quenching process, we decompose the observed red fraction into three efficiency components associated with stellar mass, size percentile, and local environment.

For each parameter, we first define a reference red fraction surface corresponding to a region of parameter space where the influence of that parameter is expected to be minimal. The reference red fractions are derived directly from the 3D red fraction grid.
For stellar mass, the reference population is defined by low-mass galaxies, $\log(M_\star/M_\odot)<9.0$, yielding 
\begin{equation}
f_{{\rm ref},m}(P_{\rm size},\delta)=\min_{\log(M_\star/M_\odot)<9.0}f_{\rm red}(M_\star,P_{\rm size},\delta).
\end{equation}
For size percentile, the reference population is defined by the most extended galaxies, $P_{\rm size}\ge80\%$, yielding 
\begin{equation}
f_{{\rm ref},s}(M_\star,\delta)=\min_{P_{\rm size}\ge80\%}f_{\rm red}(M_\star,P_{\rm size},\delta).
\end{equation}
For local environment, the reference population is defined by low-density regions, $\delta\le1$, yielding 
\begin{equation}
f_{{\rm ref},\delta}(M_\star,P_{\rm size})=\min_{\delta\le1}f_{\rm red}(M_\star,P_{\rm size},\delta).
\end{equation}
In each case, this procedure defines a two-dimensional reference surface that preserves the dependence on the remaining two parameters. This choice provides the closest empirical approximation to the baseline galaxy population prior to the action of the associated quenching channel.

Using these reference populations, we define the mass quenching efficiency ($\epsilon_m$), the structural quenching efficiency ($\epsilon_s$), and the environmental quenching efficiency ($\epsilon_\delta$) as
\begin{equation}
\epsilon_m=\frac{f_{\rm red}-f_{{\rm ref},m}}{1-f_{{\rm ref},m}},
~~
\epsilon_s=\frac{f_{\rm red}-f_{{\rm ref},s}}{1-f_{{\rm ref},s}},
~~
\epsilon_\delta=\frac{f_{\rm red}-f_{{\rm ref},\delta}}{1-f_{{\rm ref},\delta}}.
\label{eq:qeff}
\end{equation}
These quantities represent the excess red fraction relative to the corresponding reference population, normalised by the remaining blue galaxy fraction available to be quenched. By construction, the efficiencies range from approximately zero when the observed red fraction equals the adopted reference value, to unity when the population is fully quenched relative to that baseline. The definition of the quenching efficiencies follows the general philosophy introduced by \citet{Peng2010,Peng2012}, which we extend here to a 3D parameter space.

The top panels of Fig.~\ref{fig:eff} present the mass quenching efficiency, $\epsilon_m$, across the 3D parameter space. The efficiency exhibits a strong and nearly monotonic dependence on stellar mass, increasing from values close to zero at $\log(M_\star/M_\odot)\lesssim9$ to values approaching unity above $\log(M_\star/M_\odot)\gtrsim11$. A secondary dependence on size percentile is also visible, with compact galaxies (low $P_{\rm size}$) reaching high mass quenching efficiencies at systematically lower stellar masses than their more extended counterparts, whereas variations with local environment remain comparatively weak.

The structural quenching efficiency, $\epsilon_s$, is shown in the middle panels of Fig.~\ref{fig:eff}. Compact galaxies (low $P_{\rm size}$) exhibit significantly larger values of $\epsilon_s$ than their more extended counterparts, demonstrating a close connection between galaxy compactness and quenching. High structural quenching efficiencies are primarily found among compact galaxies with intermediate-to-high stellar masses ($\log(M_\star/M_\odot)\gtrsim9.5$). Compared to the mass quenching efficiency, $\epsilon_s$ exhibits a more extended distribution towards dense environments at intermediate stellar masses, suggesting that environmental effects may contribute to enhancing the role of compactness in the quenching process.

The bottom panels of Fig.~\ref{fig:eff} show the environmental quenching efficiency, $\epsilon_\delta$. Compared to the mass and structural quenching efficiencies, the high quenching efficiency regime of $\epsilon_\delta$ is confined to a substantially smaller region of the 3D parameter space. Galaxies residing in low-density environments or with high size percentiles generally exhibit environmental quenching efficiencies close to zero. Significant environmental quenching is primarily confined to a restricted population of relatively compact galaxies ($P_{\rm size}\lesssim40\%$) with $\log(M_\star/M_\odot)\gtrsim9$ residing in dense environments ($\log(1+\delta)\gtrsim1.5$). This indicates that environmental quenching is not universal, but preferentially acts on relatively compact galaxies residing in dense environments.

To quantify the relative dominance of the three quenching channels within the high-efficiency regime, we identify grid cells with $\max(\epsilon_m,\epsilon_s,\epsilon_\delta)\ge0.5$ and determine which efficiency component is largest in each cell. Restricting the analysis to cells in which the largest efficiency exceeds the second-largest by at least 0.1, we find that approximately 58\% of the cells are mass-dominated and roughly 42\% are structure-dominated, while no cells are dominated by environmental quenching efficiency. Mass-dominated cells are concentrated primarily in the high-mass ($\log(M_\star/M_\odot)\gtrsim10.5$) and relatively high size percentiles ($P_{\rm size}\gtrsim 50\%$) regime, whereas structure-dominated cells are preferentially found in intermediate-mass ($9.0\lesssim\log(M_\star/M_\odot)\lesssim 10.5$) and more compact ($P_{\rm size}\lesssim 50\%$) regions. This result demonstrates that the regions exhibiting clearly dominant quenching behaviour are associated almost exclusively with stellar mass and galaxy structure. Environmental quenching contributes to the overall quenching pattern but rarely constitutes the primary quenching channel.

\subsection{Testing an independent-channel quenching model}

The different spatial distributions of the three efficiency components suggest that they trace complementary aspects of the quenching process. This naturally motivates testing whether their combined action can reproduce the observed 3D red fraction distribution. Under the assumption that the three channels operate independently, the probability that a galaxy remains star-forming is given by the product of the probabilities of escaping each quenching channel individually. The probability of being quenched is therefore given by the complement of this quantity,
\begin{equation}
f_{\rm red,model}=1-\left(1-\epsilon_m\right)\left(1-\epsilon_s\right)\left(1-\epsilon_\delta\right),
\label{eq:fred_model}
\end{equation}
which corresponds to the probability that a galaxy has been quenched by at least one of the three channels.

The residual between the observed and predicted red fractions is then $\Delta f_{\rm red} = f_{\rm red} - f_{\rm red,model}$.
This residual provides a quantitative measure of departures from the assumption of independent quenching channels and highlights regions of parameter space where additional correlations or higher-order effects may be present. Thus, positive residuals indicate regions where the observed red fraction exceeds the prediction of the independent-channel model, suggesting that the model does not fully capture the observed quenching behaviour in these regions and that additional processes or departures from the model assumptions may be required. Conversely, negative residuals indicate regions where the model overpredicts the observed red fraction, implying that the action of one channel may reduce the effectiveness of another and that the effects of different quenching channels are statistically coupled.

\begin{figure*}
    \centering
    \includegraphics[height=0.32\textheight]{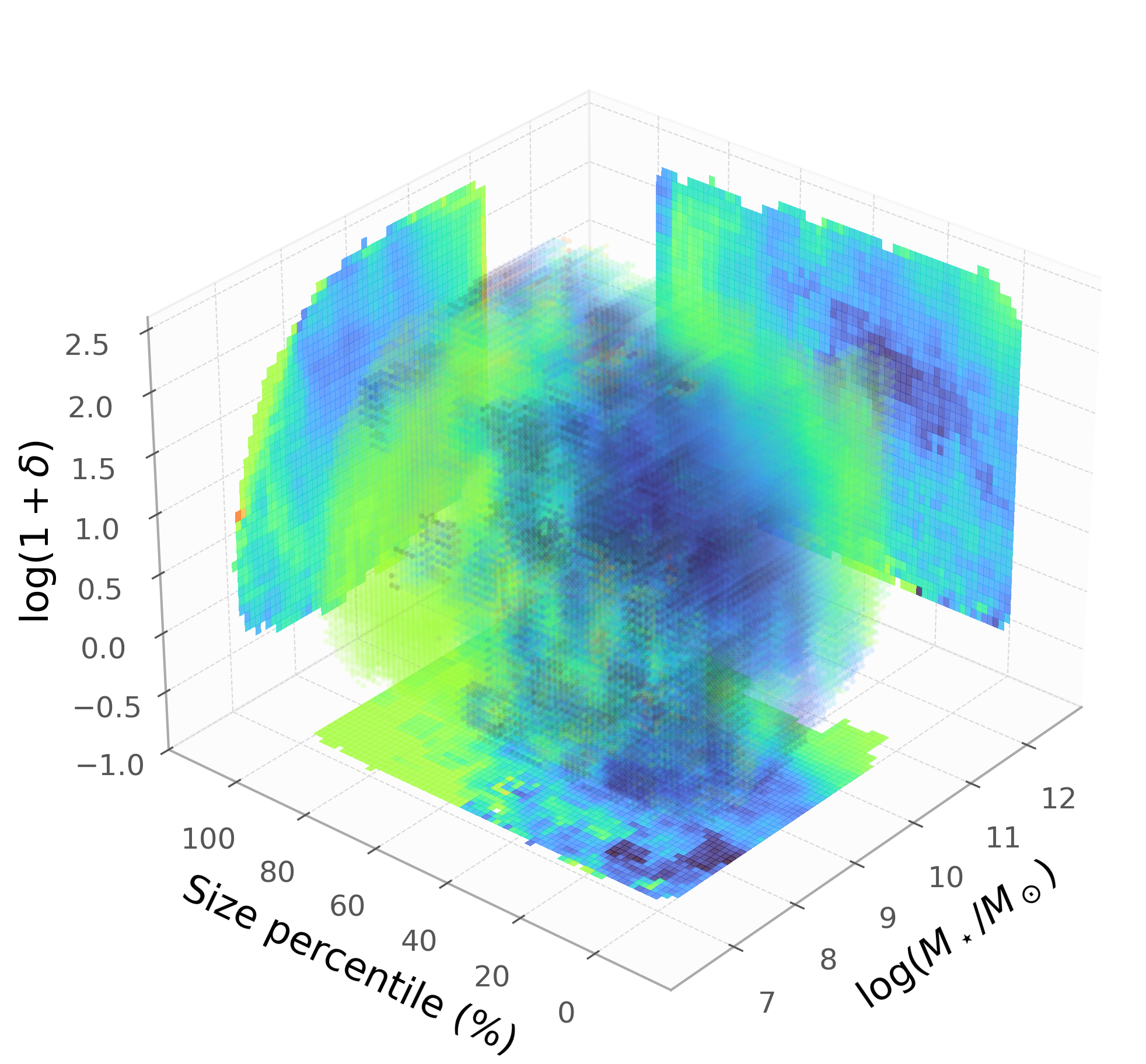}
    \includegraphics[height=0.32\textheight]{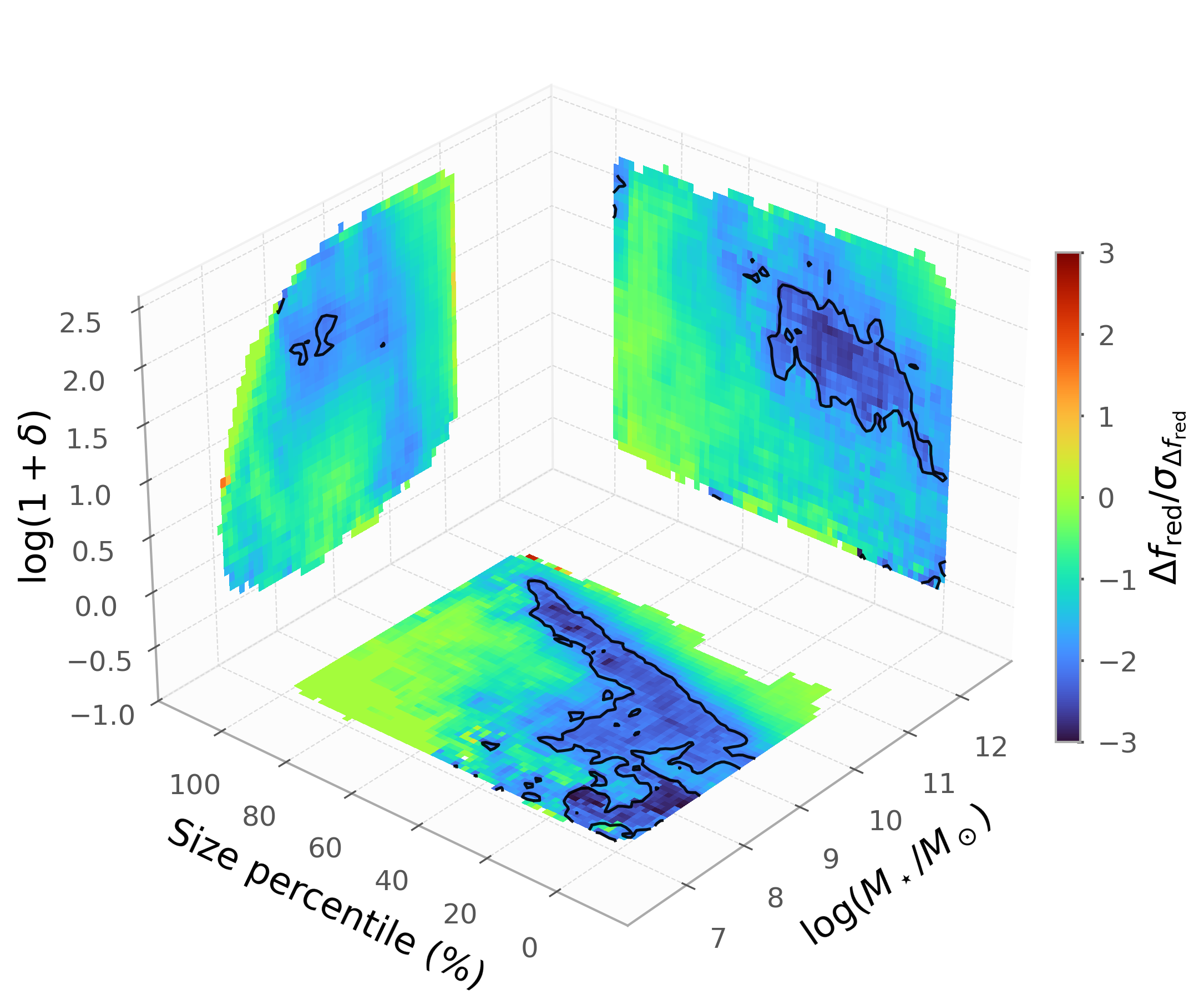}
    \caption{Distribution of the normalised residuals between the observed and model red fractions, $\Delta f_{\rm red}/\sigma_{\Delta f_{\rm red}}$, in the three-dimensional space of stellar mass, size percentile, and local overdensity. In the right panel, black contours indicate $\Delta f_{\rm red}=-2\sigma_{\Delta f_{\rm red}}$.} 
    \label{fig:Dfred} 
\end{figure*}

Figure~\ref{fig:Dfred} shows the residual distribution normalised by the global standard deviation of the residual field ($\sigma_{\Delta f_{\rm red}}\simeq0.11$), allowing the residual amplitudes to be compared directly. The residuals are generally modest, with most of the parameter space exhibiting deviations within approximately $\pm2\sigma_{\Delta f_{\rm red}}$. We further quantify the fraction of variance not captured by the independent-channel model through the ratio $\operatorname{Var}(\Delta f_{\rm red})/\operatorname{Var}(f_{\rm red})$, obtaining a value of $\simeq 0.11$. The model therefore accounts for approximately 89\% of the total variance in the observed 3D red fraction distribution, indicating that it captures the large-scale behaviour of the observed distribution.

Nevertheless, the residual distribution is significantly broader than expected from statistical fluctuations alone. To quantify this, we compute the reduced chi-square statistic
\begin{equation}
\chi_\nu^2=\frac{1}{N_{\rm cell}}\sum_{i=1}^{N_{\rm cell}}\frac{\left(f_{{\rm red},i}-f_{{\rm red,model},i}\right)^2}{\sigma_i^2},
\end{equation}
where $N_{\rm cell}$ is the number of grid cells with $\sigma_i>0$, and $\sigma_i$ is the estimated binomial uncertainty of the weighted red fraction in each grid cell, $\sigma_i=\sqrt{f_i(1-f_i)/N_{{\rm eff},i}}$. We obtain a reduced chi-square of $\chi_\nu^2 \simeq 20.4$, indicating that the residuals significantly exceed the level expected from counting statistics alone. In addition, 56.3$\%$, 29.5$\%$, and 4.5$\%$ of the valid grid cells lie beyond the 1$\sigma_{\Delta f_{\rm red}}$, 2$\sigma_{\Delta f_{\rm red}}$, and 3$\sigma_{\Delta f_{\rm red}}$ levels, respectively. These fractions greatly exceed those expected for a Gaussian error distribution with the same standard deviation, demonstrating that the residuals contain substantial systematic components. As a result, although the independent-channel model provides a good first-order description of the data, it does not fully capture the observed distribution of red galaxies throughout the 3D parameter space.

The residual distribution is characterised by coherent structures rather than random scatter, as shown in Fig.~\ref{fig:Dfred}. To quantify this spatial coherence, we compute the global Moran's $I$ statistic \citep{Moran1950}, treating adjacent grid cells in the 3D parameter space as neighbours. We obtain a strong positive spatial autocorrelation, with $I=0.914$ $(p<0.001; 1000$ permutations), demonstrating that the residual field exhibits significant spatial autocorrelation. In particular, the most prominent feature is an extended region of negative residuals located at intermediate stellar masses ($8.5 \lesssim \log(M_\star/M_\odot)\lesssim10.5$), low size percentiles ($P_{\rm size}\lesssim50\%$), and moderate-to-high local overdensities ($\log(1+\delta)\gtrsim1.0$). In this region, the independent-channel model systematically overpredicts the observed red fraction, indicating that the combined effect of mass, structural, and environmental quenching is weaker than expected under the assumption of complete independence.

These results imply that the quenching probability associated with one parameter may depend on the values of the others, violating the assumption that the three quenching channels act independently. Nevertheless, the independent-channel hypothesis provides a useful first-order approximation to the observed 3D red fraction distribution.

\section{Discussion} \label{sec:discussion}

\subsection{Comparison with previous studies}

\begin{figure*}
    \centering
    \includegraphics[scale=0.5]{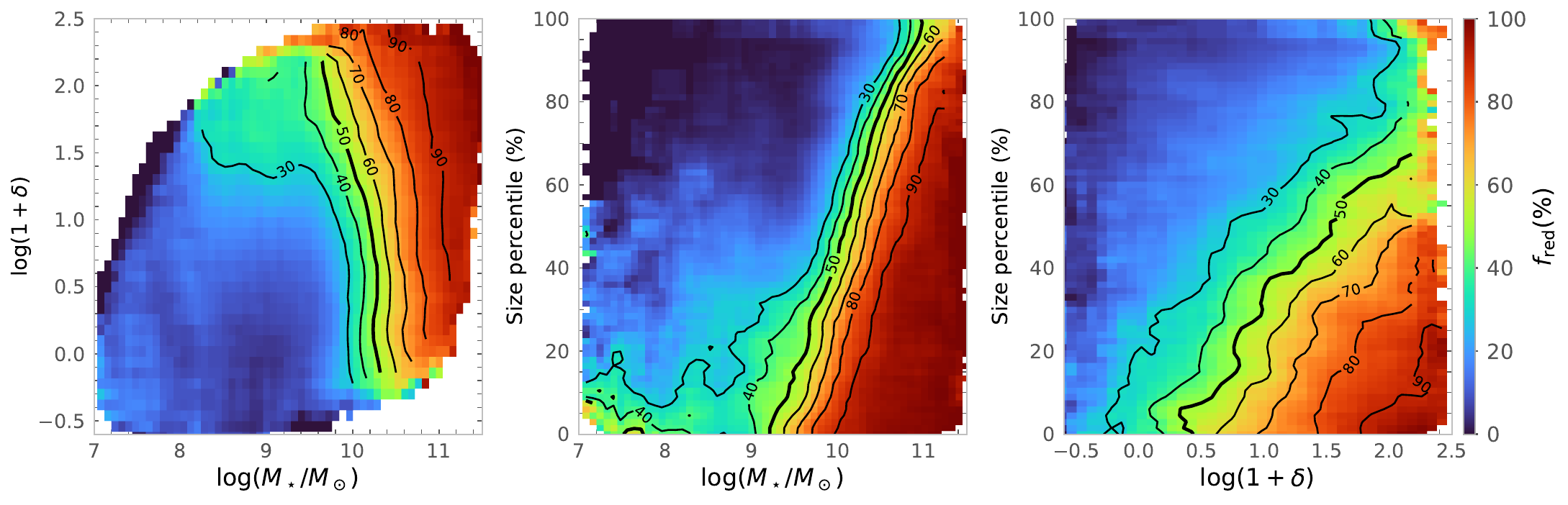}
    \caption{The red galaxy fraction, $f_{\rm red}$, projected onto the stellar mass--environment (left), stellar mass--size percentile (centre), and environment--size percentile (right) planes. In each case, the red fraction is computed by averaging over the third parameter using $N_{\rm eff}$ as weights. Black contours show levels of constant $f_{\rm red}$ from 30\% to 90\% in steps of 10\%.} 
    \label{fig:fred_2d} 
\end{figure*}

The projected distributions shown in Fig.~\ref{fig:fred_2d} allow a direct comparison with previous studies that investigated galaxy quenching using only two-dimensional parameter spaces \citep[e.g.][]{Peng2010}. The left panel, showing the dependence of the red galaxy fraction on stellar mass and local overdensity, closely resembles the framework introduced by \citet{Peng2010}. Our results broadly support the empirical framework proposed by \citet{Peng2010}, in which galaxy quenching can be described in terms of mass-dependent and environment-dependent processes (Fig. \ref{fig:fred_2d}). Consistent with their findings, we confirm a strong increase in the red galaxy fraction with stellar mass together with an additional dependence on local environment. The environmental quenching efficiency is confined to a relatively small region of parameter space and contributes substantially less to the overall variation in the red galaxy fraction than stellar mass, in agreement with the view that environmental effects represent a distinct but subdominant quenching channel.

Nevertheless, our three-dimensional analysis shows that the quenching mass scale is not universal, but varies systematically with galaxy structure (Fig.~\ref{fig:fred3d}). At fixed environment, compact galaxies reach high red fractions and high mass-quenching efficiencies at significantly lower stellar masses than more extended systems. This indicates that stellar mass and environment alone do not uniquely determine the quenching state of a galaxy.

The importance of galaxy structure has been highlighted by several previous studies. \citet{Fang2013} showed that central stellar density is more tightly connected to quiescence than total stellar mass, suggesting that the build-up of dense central regions plays a fundamental role in the shutdown of star formation. Similarly, \citet{Omand2014} demonstrated that compact galaxies exhibit significantly larger quenched fractions than extended systems at fixed stellar mass, while \citet{Woo2015} found that structural parameters are among the strongest predictors of galaxy quiescence. The central panel of Fig.~\ref{fig:fred_2d} is consistent with these results. 

However, the influence of galaxy structure on quenching cannot be understood independently of environment, as shown in the right panel of Fig.~\ref{fig:fred_2d}. At fixed environment, compact galaxies exhibit systematically higher red fractions than extended galaxies, consistent with the morphological quenching scenario proposed by previous studies \citep[e.g.][]{Martig2009}. At the same time, the environmental dependence remains visible across a broad range of structural properties. Specifically, galaxies with similar compactness can still display markedly different red fractions depending on their environment, while compact galaxies are not universally quenched, especially in low-density environments. These trends are broadly consistent with previous studies showing that environmental quenching and galaxy compactness are closely connected \citep[e.g.][]{Xu2021,Chen2022,Chen2026}. These results further indicate that neither structure nor environment alone is sufficient to explain the observed red galaxy fraction distribution.

More recently, machine-learning analyses have attempted to quantify the relative importance of different galaxy properties. Using Random Forest and related techniques, \citet{Bluck2020} concluded that stellar mass and central structural parameters are the strongest predictors of galaxy quiescence, while environmental indicators play a secondary role. Our results independently support this conclusion, with all statistical methods identifying stellar mass as the dominant predictor of the red galaxy fraction, followed by compactness and then local environment. However, the 3D red fraction maps reveal an additional aspect that cannot be inferred from global importance rankings alone: the influence of each parameter depends on the values of the other two. The characteristic stellar mass at which galaxies become predominantly red depends strongly on galaxy compactness, while the effectiveness of environmental quenching varies across the structural sequence.

Taken together, these comparisons demonstrate that classical two-dimensional descriptions of galaxy quenching capture important aspects of the phenomenon but do not provide a complete picture. Although stellar mass, structure, and environment each contribute to the quenching process, none alone defines the transition between star-forming and quiescent galaxies. Instead, the red galaxy fraction follows a genuinely three-dimensional distribution in which their effects are intrinsically intertwined.

\subsection{Quenching mechanisms in galaxies}

The results presented in the previous section indicate that the relative roles of stellar mass, compactness, and local environment vary systematically across the galaxy population. This behaviour suggests that galaxy quenching cannot be explained by a single physical mechanism operating over the entire parameter space. Instead, different quenching processes are expected to dominate in different stellar mass regimes. In the following, we discuss the physical mechanisms that are most consistent with the observational trends found in this work.

At the highest stellar masses ($\log(M_\star/M_\odot)\geq10.5$), our results suggest that galaxy quenching is primarily governed by internal processes associated with stellar mass, while galaxy structure acts as a secondary modulating factor and environmental effects remain comparatively weak. This picture is consistent with halo quenching, in which the accretion of cold gas is suppressed once the host dark matter halo exceeds a critical mass \citep{Dekel2006}, together with AGN feedback capable of heating or expelling the remaining gas reservoir \citep{Fabian2012}. The enhanced red fractions observed among some of the most compact galaxies could also be consistent with morphological quenching scenarios, in which the growth of a dense central stellar component stabilises the gaseous disc against gravitational instabilities and suppresses star formation \citep{Martig2009}.

At intermediate stellar masses ($9\leq\log(M_\star/M_\odot)<10.5$), our results indicate that structural transformation and environmental processing are closely coupled. Compact galaxies are substantially more likely to be quenched than extended systems, while environmental effects become most effective among galaxies that are already relatively compact. This suggests that environment does not act as an independent quenching mechanism, but rather enhances quenching in galaxies that are already structurally predisposed to cease forming stars \citep{Chen2026}. Thus, in this mass regime, galaxy interactions and mergers may drive gas inflows towards the central regions, increasing central stellar densities and potentially triggering AGN activity. Such processes can promote the formation of compact systems and facilitate the shutdown of star formation \citep{Martig2009,Fang2013}. In addition, tidal interactions can disrupt the outer stellar components of galaxies and contribute to the formation of more compact systems \citep{Aguerri2004,Aguerri2009}. Environmental mechanisms such as starvation and gas stripping may further suppress star formation by removing or preventing the replenishment of the cold-gas reservoir. 

For low-mass galaxies ($\log(M_\star/M_\odot)<9$), neither stellar mass nor compactness alone appears capable of producing efficient quenching. Although the observational incompleteness affecting the highest-density environments prevents firm conclusions, the available data suggest that environmental processes become increasingly important in this regime. Mechanisms such as tidal interactions, ram-pressure stripping, and starvation are therefore plausible candidates for producing the observed quenching of low-mass galaxies.

These results support a unified picture in which galaxy quenching is governed by the coupled action of stellar mass, galaxy structure, and local environment, with their relative importance varying systematically across the galaxy population. Internal mechanisms associated with stellar mass dominate at the highest masses, structural transformation becomes the key ingredient at intermediate masses, and environmental processes gain increasing relevance towards lower stellar masses. Rather than representing independent quenching channels, these mechanisms appear to operate in an interdependent manner whose relative contribution depends on the position of a galaxy within the three-dimensional parameter space.

\section{Conclusions} \label{sec:conclusions}

Using a sample of approximately 89\,000 nearby galaxies drawn from the SDSS-DR16 and DESI-DR1 surveys, we investigated galaxy quenching in the three-dimensional parameter space defined by stellar mass, size percentile, and local environment. By constructing the three-dimensional red galaxy fraction distribution and decomposing it into mass, structural, and environmental quenching efficiencies, we explored the relative importance and interplay of these three quenching channels.

The red galaxy fraction exhibits a smooth three-dimensional distribution that depends simultaneously on stellar mass, compactness, and local environment. The transition between predominantly star-forming and quenched populations occupies a broad region of parameter space rather than occurring at a single characteristic stellar mass. In particular, compact galaxies reach high red fractions at lower stellar masses than more extended ones, indicating that the stellar mass scale associated with quenching is not universal but depends on galaxy structure.

Multiple statistical methods consistently identify stellar mass as the dominant predictor of the red galaxy fraction, accounting for approximately 50--60$\%$ of the variation, followed by compactness (25--35$\%$) and local environment (10--20$\%$). Furthermore, stellar mass and compactness together explain more than 91$\%$ of the variation in the red fraction distribution.

The three quenching-efficiency components exhibit distinct spatial domains. Mass quenching occupies the largest region of parameter space, structural quenching is associated with compact galaxies, whereas environmental quenching is primarily confined to dense environments. The high-efficiency regime is almost entirely associated with stellar mass and compactness, indicating that environment mainly acts as a secondary modulation of the quenching process.

Their relative importance varies systematically across the galaxy population. At high stellar masses ($\log(M_\star/M_\odot)\geq10.5$), quenching is primarily associated with internal processes linked to stellar mass and modulated by compactness, with environmental effects playing only a minor role. At intermediate stellar masses ($9\leq\log(M_\star/M_\odot)<10.5$), compactness becomes the dominant factor, while environmental effects also enhance quenching among compact systems. At low stellar masses ($\log(M_\star/M_\odot)<9$), quenching is generally inefficient and appears to be associated with environmental processes, although observational incompleteness limits our ability to probe the highest-density environments.

The independent-channel model largely reproduces the overall three-dimensional red fraction distribution, indicating that the effects of stellar mass, compactness, and local environment are approximately separable to first order. Nevertheless, the remaining systematic residuals show that the three quenching channels are not fully independent but partially coupled.

Overall, our results support a unified picture in which galaxy quenching is governed by the coupled action of stellar mass, galaxy structure, and environment, with their relative importance decreasing from stellar mass to galaxy structure and then to environment.

\begin{acknowledgements}
GC, JALA and CdB acknowledge support from the Agencia Estatal de Investigación del Ministerio de Ciencia, Innovación y Universidades (MCIU/AEI) under grant WEAVE: EXPLORING THE COSMIC ORIGINAL SYMPHONY, FROM STARS TO GALAXY CLUSTERS and the European Regional Development Fund (ERDF) with reference PID2023-153342NBI00/10.13039/501100011033. CdB also acknowledges support from a Beatriz Galindo Senior Fellowship (BG22/00166) from the MICIU, and support from The Universidad de La Laguna (ULL) and the Consejería de Economía, Conocimiento y Empleo of the Gobierno de Canarias (2024/347). SZ acknowledges the financial support provided by the Governments of Spain and Arag\'on through their general budgets and the Fondo de Inversiones de Teruel, the Aragonese Government through the Research Group E16\_23R, and the Spanish Ministry of Science and Innovation and the European Union - NextGenerationEU through the Recovery and Resilience Facility project ICTS-MRR-2021-03-CEFCA. 
Funding for the Sloan Digital Sky Survey IV has been provided by the Alfred P. Sloan Foundation, the U.S. Department of Energy Office of Science, and the Participating Institutions. SDSS acknowledges support and resources from the Center for High-Performance Computing at the University of Utah. The SDSS web site is www.sdss4.org. SDSS is managed by the Astrophysical Research Consortium for the Participating Institutions of the SDSS Collaboration. This work also makes use of data from the Dark Energy Spectroscopic Instrument (DESI), managed by Lawrence Berkeley National Laboratory and supported by the U.S. Department of Energy under Contract No. DE-AC02-05CH11231, the National Energy Research Scientific Computing Center, and other funding agencies and DESI Member Institutions (www.desi.lbl.gov).

\end{acknowledgements}

\bibliography{bibliografia}

\begin{appendix}

\raggedbottom

\section{Robustness to sample incompleteness} \label{app:completeness}

\subsection{Stellar mass incompleteness} \label{app:Ms_comp}

\begin{figure}[!hb]
    \centering
    \includegraphics[scale=0.525]{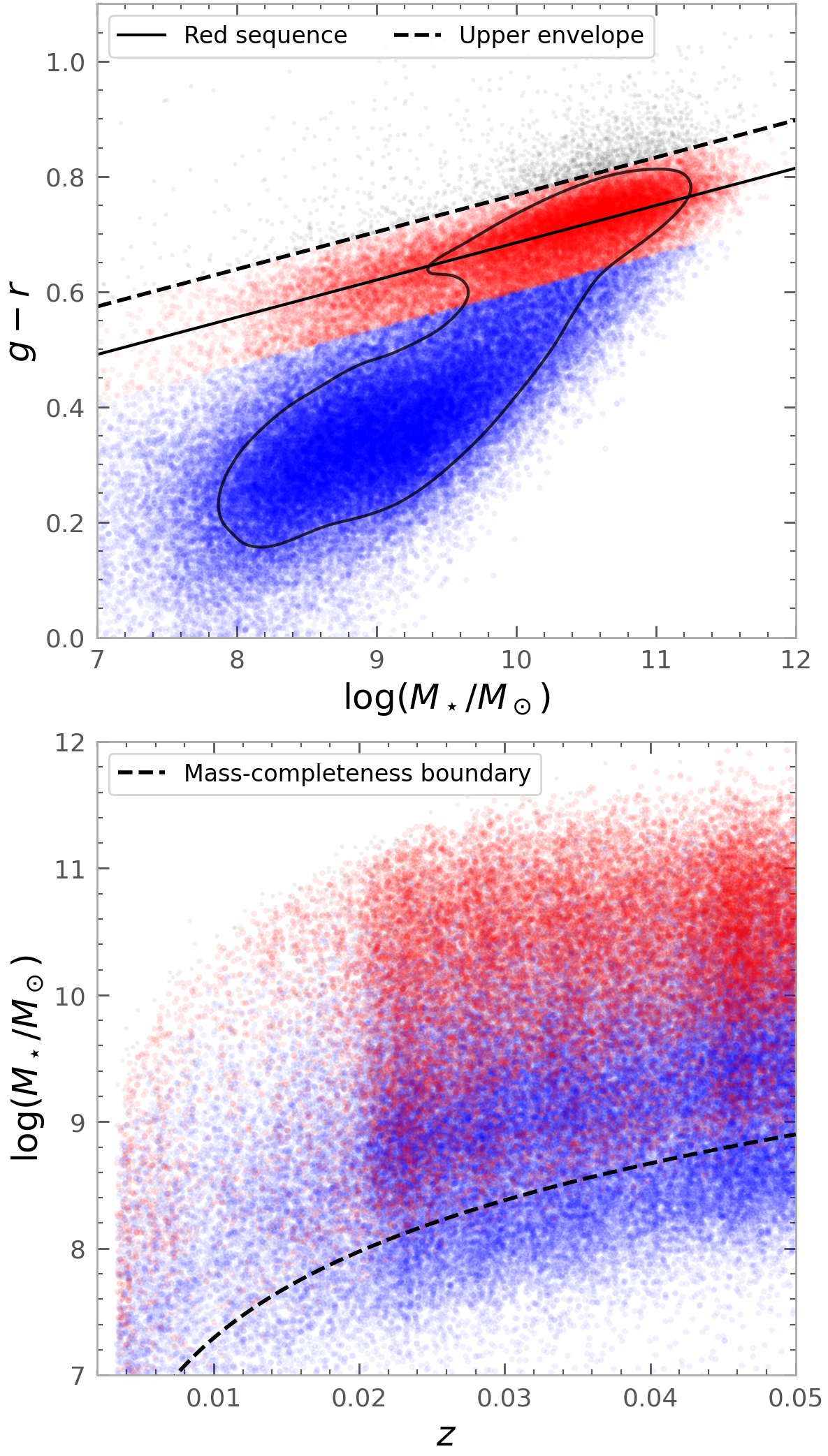}
    \caption{Mass completeness selection for the flux-limited sample ($m_r\leq20.18$). Top: Rest-frame colour--mass diagram, with the solid and dashed black lines indicating the fitted red sequence and its upper $2\sigma_{\rm RS}$ envelope, respectively. The black contour encloses 68.3\% of the galaxies. Bottom: Stellar mass as a function of redshift, with the dashed black curve showing the mass-completeness boundary derived from the upper red-sequence envelope. Red and blue points represent the corresponding galaxy populations.} 
    \label{fig:Ms_comp} 
\end{figure}

The flux-limited sample adopted in the main analysis may be affected by stellar mass incompleteness, particularly in the low-mass regime, because galaxies with different colours have different stellar mass-to-light ratios. At a given stellar mass, red galaxies generally have higher mass-to-light ratios than blue galaxies and may therefore reach the faint apparent-magnitude limit at lower redshifts. We retain the flux-limited sample in the main analysis to maximise the sample size and coverage of the three-dimensional parameter space, particularly at low stellar masses. To assess the sensitivity of our results to stellar mass incompleteness, we constructed a mass-completeness boundary following an approach similar to that described by \citet{vandenBosch2008}.

We first defined a conservative colour boundary using the upper envelope of the red sequence (RS), $(g-r)_{\rm upper}=(g-r)_{\rm RS}+2\sigma_{\rm RS}$, as shown in the top panel of Fig.~\ref{fig:Ms_comp}. Combining this relation with the stellar mass-to-light ratio calibration of \citet{Roediger2015}, the adopted faint apparent-magnitude limit ($m_r=20.18$), and the $K$-corrections of \citet{Chilingarian2010}, we derived the limiting stellar mass as a function of redshift, $M_{\star,\lim}(z)$. The resulting boundary is shown in the bottom panel of Fig.~\ref{fig:Ms_comp}. We then constructed a mass-complete subsample by retaining 73\,346 galaxies satisfying $M_\star\geq M_{\star,\lim}(z)$.

\begin{figure}[!hb]
    \centering
    \includegraphics[scale=0.5]{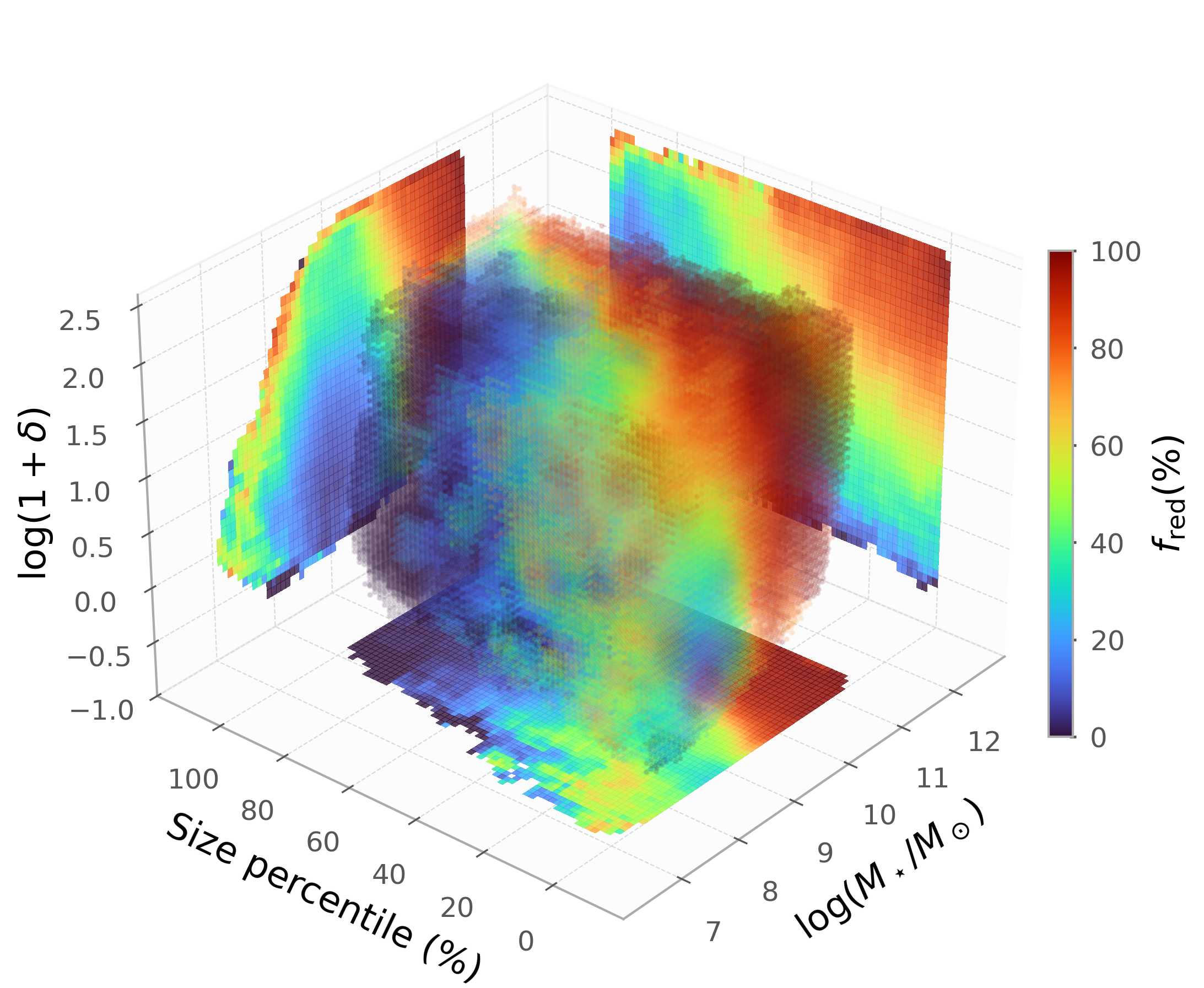}
    \caption{The red galaxy fraction, $f_{\rm red}$, for the mass-complete subsample in the three-dimensional parameter space defined by stellar mass, size percentile, and local overdensity. The coloured surfaces on the coordinate planes show the corresponding projections.} 
    \label{fig:fred_Ms_comp} 
\end{figure}

We repeated the three-dimensional red fraction analysis using this subsample, as shown in Fig.~\ref{fig:fred_Ms_comp} and Table~\ref{tab:importance_robustness}. The overall distribution remains similar to that of the flux-limited sample, with the red fraction increasing towards higher stellar masses, lower size percentiles, and denser environments. However, the mass-complete subsample exhibits somewhat higher red fractions among low-mass galaxies in high-density environments. This may indicate an enhanced role of environmental quenching at low stellar masses, but the proximity to the boundaries of the sampled parameter space and limited statistics prevent firm conclusions. Further investigation with larger and more complete samples is therefore desired. The relative importance of the three parameters also changes only slightly, with all four statistical methods consistently identifying stellar mass as the dominant predictor, followed by size percentile and local environment. These results confirm that the main conclusions are robust to the adopted stellar mass completeness selection.

\begin{table*}
\setlength{\tabcolsep}{8pt}
\renewcommand{\arraystretch}{1.2}
\caption{Robustness of the relative importance of stellar mass, size percentile, and local environment under different sample selections, completeness corrections, and parameter definitions.}
\label{tab:importance_robustness}
\centering
\begin{tabular}{llccc}
\hline
Configuration & Method & $\log M_\star$ & $P_{\rm size}$ & Environment \\
\hline
Fiducial
& $R^2$ analysis
& $0.572\pm0.002$ & $0.289\pm0.003$ & $0.225\pm0.002$ \\
& Random Forest
& $0.582\pm0.003$ & $0.316\pm0.003$ & $0.102\pm0.002$ \\
& Permutation
& $1.300\pm0.011$ & $0.724\pm0.006$ & $0.226\pm0.003$ \\
& SHAP
& $0.227\pm0.005$ & $0.160\pm0.003$ & $0.068\pm0.002$ \\
\hline
Mass-complete
& $R^2$ analysis
& $0.526\pm0.002$ & $0.316\pm0.003$ & $0.196\pm0.002$ \\
& Random Forest
& $0.549\pm0.004$ & $0.355\pm0.003$ & $0.095\pm0.002$ \\
& Permutation
& $1.229\pm0.011$ & $0.797\pm0.008$ & $0.230\pm0.002$ \\
& SHAP
& $0.218\pm0.005$ & $0.169\pm0.003$ & $0.079\pm0.002$ \\
\hline
Additional $C_{\rm phot}$
& $R^2$ analysis
& $0.562\pm0.002$ & $0.273\pm0.003$ & $0.227\pm0.002$ \\
& Random Forest
& $0.578\pm0.003$ & $0.312\pm0.003$ & $0.110\pm0.002$ \\
& Permutation
& $1.303\pm0.011$ & $0.733\pm0.007$ & $0.240\pm0.003$ \\
& SHAP
& $0.227\pm0.004$ & $0.155\pm0.003$ & $0.075\pm0.002$ \\
\hline
NSA S\'ersic $R_{\rm 50}$
& $R^2$ analysis
& $0.732\pm0.002$ & $0.163\pm0.002$ & $0.157\pm0.002$ \\
& Random Forest
& $0.763\pm0.003$ & $0.194\pm0.003$ & $0.043\pm0.001$ \\
& Permutation
& $1.668\pm0.014$ & $0.456\pm0.005$ & $0.105\pm0.001$ \\
& SHAP
& $0.269\pm0.005$ & $0.118\pm0.002$ & $0.049\pm0.001$ \\
\hline
$P_{\rm env}$
& $R^2$ analysis
& $0.551\pm0.002$ & $0.296\pm0.002$ & $0.073\pm0.001$ \\
& Random Forest
& $0.579\pm0.002$ & $0.326\pm0.002$ & $0.095\pm0.001$ \\
& Permutation
& $1.389\pm0.008$ & $0.760\pm0.005$ & $0.205\pm0.002$ \\
& SHAP
& $0.239\pm0.005$ & $0.154\pm0.003$ & $0.062\pm0.001$ \\
\hline
$P_{\rm env}$ (DDP1)
& $R^2$ analysis
& $0.560\pm0.002$ & $0.276\pm0.002$ & $0.091\pm0.001$ \\
& Random Forest
& $0.590\pm0.002$ & $0.303\pm0.002$ & $0.107\pm0.001$ \\
& Permutation
& $1.426\pm0.007$ & $0.693\pm0.004$ & $0.224\pm0.002$ \\
& SHAP
& $0.239\pm0.005$ & $0.148\pm0.003$ & $0.059\pm0.002$ \\
\hline
$P_{\rm env}$ (DDP2)
& $R^2$ analysis
& $0.533\pm0.002$ & $0.262\pm0.002$ & $0.149\pm0.002$ \\
& Random Forest
& $0.557\pm0.002$ & $0.296\pm0.003$ & $0.147\pm0.002$ \\
& Permutation
& $1.362\pm0.007$ & $0.650\pm0.004$ & $0.299\pm0.002$ \\
& SHAP
& $0.247\pm0.005$ & $0.144\pm0.003$ & $0.080\pm0.002$ \\
\hline
\end{tabular}
\tablefoot{The fiducial configuration adopts the sample selection and statistical weights described in Sect.~\ref{sec:data}. The mass-complete and additional $C_{\rm phot}$ configurations test the effects of stellar mass and surface-brightness incompleteness, respectively (Appendix~\ref{app:completeness}). The environment is characterised by $\log(1+\delta)$, except for the three $P_{\rm env}$ configurations, which use mass-normalised environment percentiles derived from the original overdensity, DDP1, and DDP2, respectively (Appendix~\ref{aap:Penv}). $P_{\rm size}$ is based on the SDSS Petrosian half-light radius (Sect.~\ref{subsec:Psize}), except for the S\'ersic configuration, which uses the NSA S\'ersic half-light radius (Appendix~\ref{app:Psize}). Uncertainties are estimated from bootstrap resampling ($R^2$), tree-to-tree scatter (Random Forest), repeated permutations (Permutation), and standard errors of mean absolute SHAP values.}
\end{table*}

\FloatBarrier

\subsection{Photometric surface-brightness incompleteness}
\label{app:sb_completeness}

\begin{figure}
    \centering
    \includegraphics[scale=0.5]{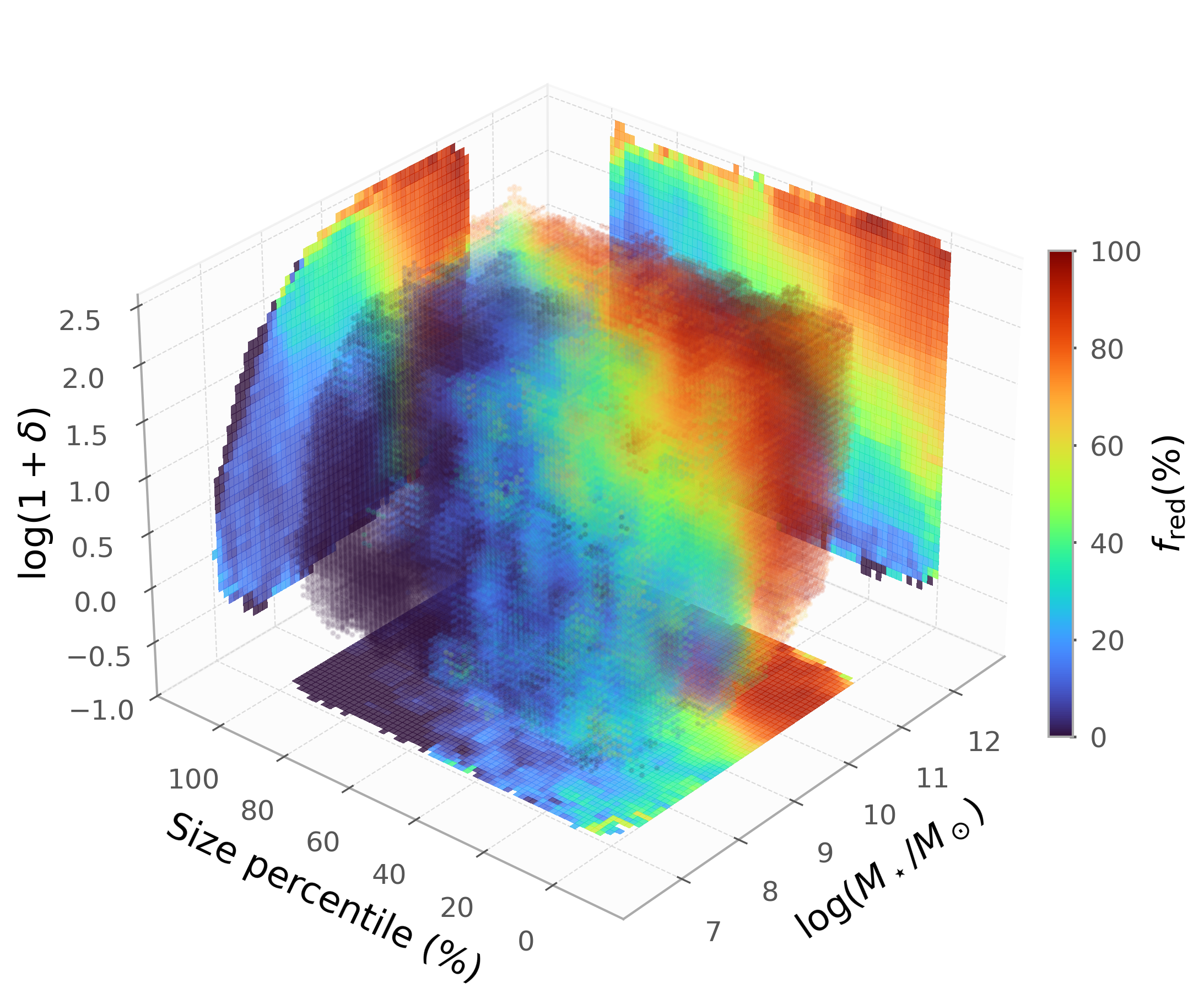}
    \caption{The red galaxy fraction, $f_{\rm red}$, obtained using additional photometric surface-brightness completeness weights in the three-dimensional parameter space defined by stellar mass, size percentile, and local overdensity. The coloured surfaces on the coordinate planes show the corresponding projections.} 
    \label{fig:fred_w_photo} 
\end{figure}

The spectroscopic completeness correction adopted in the main analysis, $C_{\rm spec}(m_r,g-r,\mu_{50,r})$, accounts for the dependence of spectroscopic selection on surface brightness. To further assess the possible effects of photometric surface-brightness incompleteness, particularly at low stellar masses, we perform an additional robustness test using the photometric completeness function, $C_{\rm phot}(\mu_{50,r})$, reported by \citet{Blanton2005}. We interpolate the published measurements and extrapolate towards lower surface brightness using an exponential decline fitted to the final three data points. An additional photometric completeness correction is then applied to the original statistical weight defined in Eq.~(\ref{eq:weight}), giving $w'=w\,C_{\rm phot}^{-1}$.

Using these modified weights, we repeat the three-dimensional red fraction and relative importance analyses, while retaining the original definitions of stellar mass, size percentile, and local overdensity. The resulting three-dimensional distribution of $f_{\rm red}$ (Fig.~\ref{fig:fred_w_photo}) shows similar trends to the original analysis, while the relative importance analysis (see ``Additional $C_{\rm phot}$'' in Table~\ref{tab:importance_robustness}) preserves the ranking of stellar mass, size percentile, and local environment. Although the photometric completeness function of \citet{Blanton2005} was calibrated over a brighter magnitude range than that of our sample, this additional robustness test suggests that the main conclusions are not substantially affected by the assumed surface-brightness incompleteness.

\FloatBarrier

\section{Robustness of the size percentile}  \label{app:Psize}

\subsection{Statistical stability of the size percentile} 

\begin{figure}
    \centering
    \includegraphics[scale=0.54]{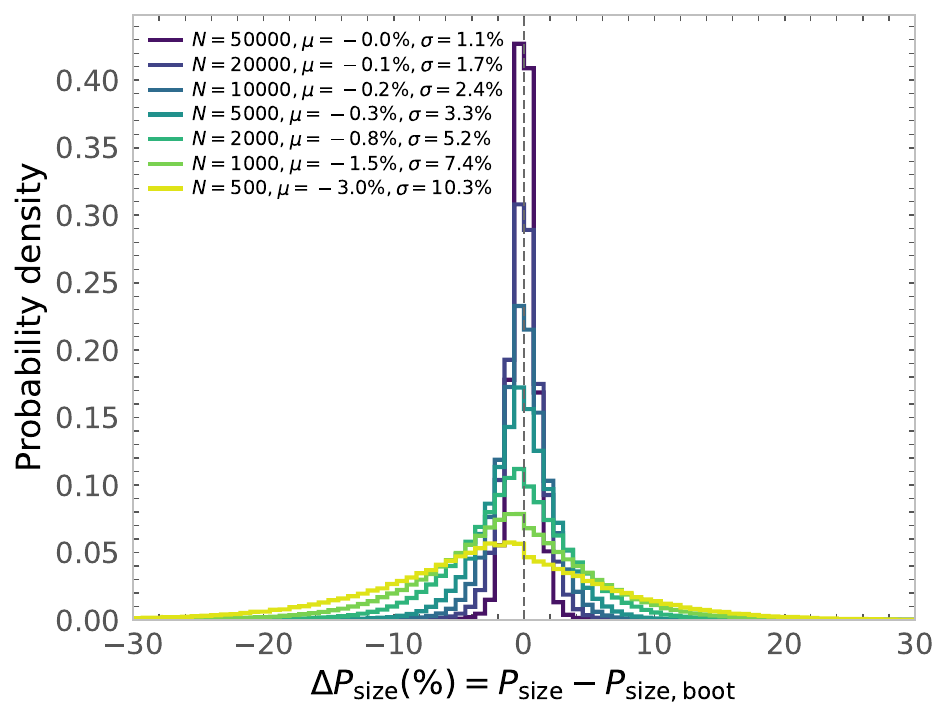}
    \caption{Distribution of the residual size percentile, $\Delta P_{\rm size} = P_{\rm size}-P_{\rm size,boot}$, obtained from bootstrap resampling. For each sample size $N$, 1000 independent bootstrap realisations were generated by randomly resampling $N$ galaxies from the sample with replacement. $P_{\rm size,boot}$ was recomputed independently for each realisation, and the residual was measured relative to the original $P_{\rm size}$ values. The legend lists the mean residual ($\mu$) and the corresponding standard deviation ($\sigma$) of each distribution.} 
    \label{fig:dPsize} 
\end{figure}

The size percentile, $P_{\rm size}$, is a sample-defined quantity obtained by ranking galaxies according to their physical size within a given stellar mass interval rather than a directly observed physical parameter. Consequently, the percentile assigned to an individual galaxy depends on how well the parent sample represents the underlying size distribution. It is therefore useful to quantify how the statistical uncertainty of the percentile estimator depends on the size of the parent sample.

To evaluate this effect, we performed a bootstrap analysis using the working sample of 88\,750 galaxies. For a given sample size $N$, we generated 1000 independent bootstrap realisations by randomly resampling $N$ galaxies with replacement. The size-percentile distribution was recomputed independently for each realisation, and the residual $\Delta P_{\rm size} = P_{\rm size}-P_{\rm size,boot}$ was measured relative to the size percentile obtained from the original sample.

Figure~\ref{fig:dPsize} presents the resulting distributions of $\Delta P_{\rm size}$ for different bootstrap sample sizes. For the largest bootstrap samples ($N=50000$), the uncertainty is already close to $1\%$, demonstrating that the percentile estimator is highly stable for large parent samples. As the sample size decreases, the dispersion gradually increases to about $2\%$ for $N\sim20000$, $5\%$ for $N\sim2000$, and $10\%$ for $N=500$. These results demonstrate that the statistical uncertainty of $P_{\rm size}$ rapidly decreases with increasing parent-sample size. More generally, this analysis also illustrates the sample size required to robustly recover a percentile-based structural parameter. A parent sample containing approximately $2000$ galaxies is sufficient to recover the size-percentile distribution with a typical uncertainty of about $5\%$, while samples of order $20000$ galaxies reduce the uncertainty to below $2\%$.

\subsection{Sensitivity to the size estimator} \label{app:Psize_Sersic}

We further assess the sensitivity of $P_{\rm size}$ and the resulting quenching trends to the adopted size estimator. In the main analysis, galaxy sizes are characterised by the SDSS Petrosian half-light radius, $R_{50}$, which may be affected by galaxy concentration and surface-brightness profiles. To test the impact of an alternative size measurement, we cross-matched our working sample with the NASA--Sloan Atlas (NSA; \citealt{Blanton2011}) within $2$ arcsec, obtaining 52\,239 matched galaxies. We adopted the $r$-band S\'ersic half-light radius derived from S\'ersic profile fitting as a second size estimator. We then recomputed $P_{\rm size}$ using the same stellar masses and percentile definition as in the main analysis.

\begin{figure}
    \centering
    \includegraphics[scale=0.55]{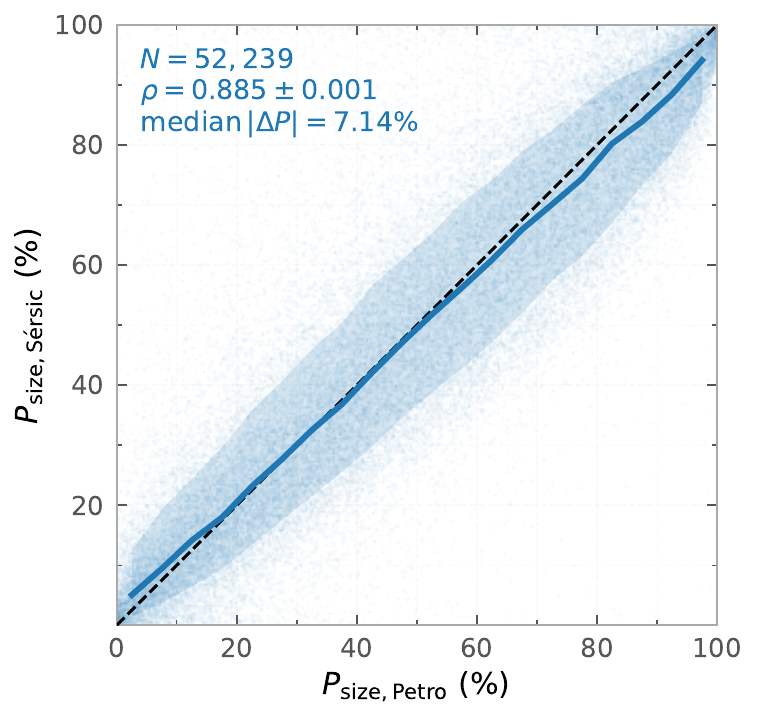}
    \caption{Comparison of the mass-normalised size percentiles derived from the SDSS Petrosian half-light radii and those obtained using NSA S\'ersic half-light radii. The solid curve shows the median relation, with the shaded region indicating the 16th--84th percentile range. The Spearman correlation coefficient and its uncertainty, estimated from 1000 bootstrap resamples, are indicated together with the sample size and median absolute percentile difference.}
    \label{fig:Psize_comparison} 
\end{figure}

\begin{figure}
    \centering
    \includegraphics[scale=0.5]{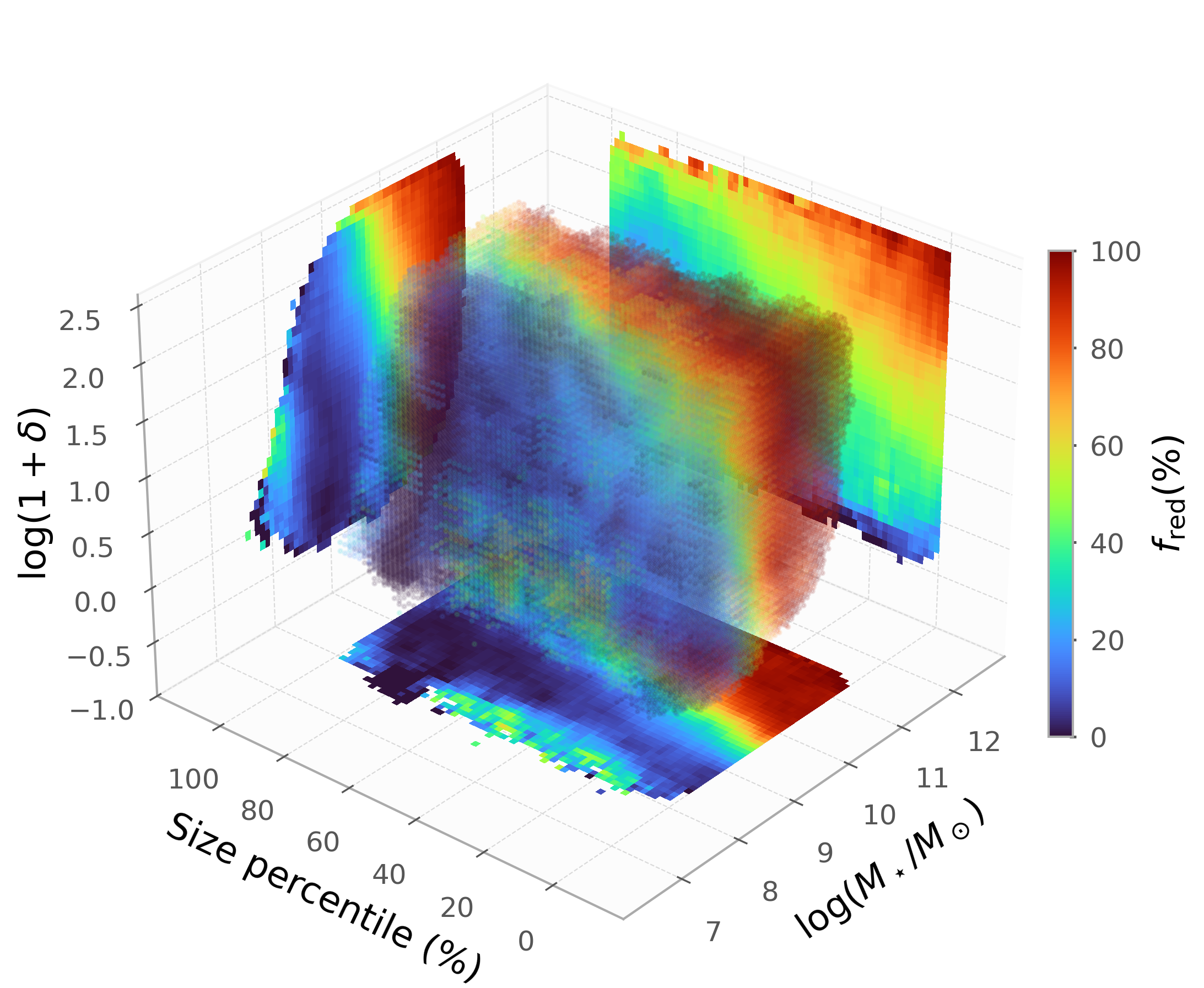}
    \caption{The red galaxy fraction, $f_{\rm red}$, in the three-dimensional parameter space defined by stellar mass, S\'ersic-based size percentile, and local overdensity for the NSA-matched sample.} 
    \label{fig:fred_Psize_NSA} 
\end{figure}

Figure~\ref{fig:Psize_comparison} compares the S\'ersic-based size percentiles with those derived from the original SDSS Petrosian half-light radii, recomputed for the same matched sample. The two measurements show a strong correlation, with a Spearman coefficient of $\rho=0.885\pm0.001$ and a median absolute percentile difference of $7.14\%$. This indicates that the overall size rankings remain strongly correlated regardless of the differences between the two size estimators. We further repeated the three-dimensional red fraction analysis using the S\'ersic-based size percentiles. The resulting distribution (Fig.~\ref{fig:fred_Psize_NSA}) shows trends consistent with those in our main analysis (Fig.~\ref{fig:fred3d}). The relative importance analysis also preserves the same ranking, with stellar mass being the dominant predictor, followed by size percentile and local environment (see ``NSA S\'ersic $R_{\rm 50}$'' in Table~\ref{tab:importance_robustness}), although the importance of stellar mass increases while the importance of the other two parameters decreases. These quantitative differences may partly reflect the smaller NSA-matched sample, particularly at low stellar masses, where fewer than 20\% of galaxies with $\log(M_\star/M_\odot)<8.5$ are matched. 

\FloatBarrier

\section{Robustness of the environmental characterisation}
\label{aap:Penv}

\begin{figure}
    \centering
    \includegraphics[scale=0.5]{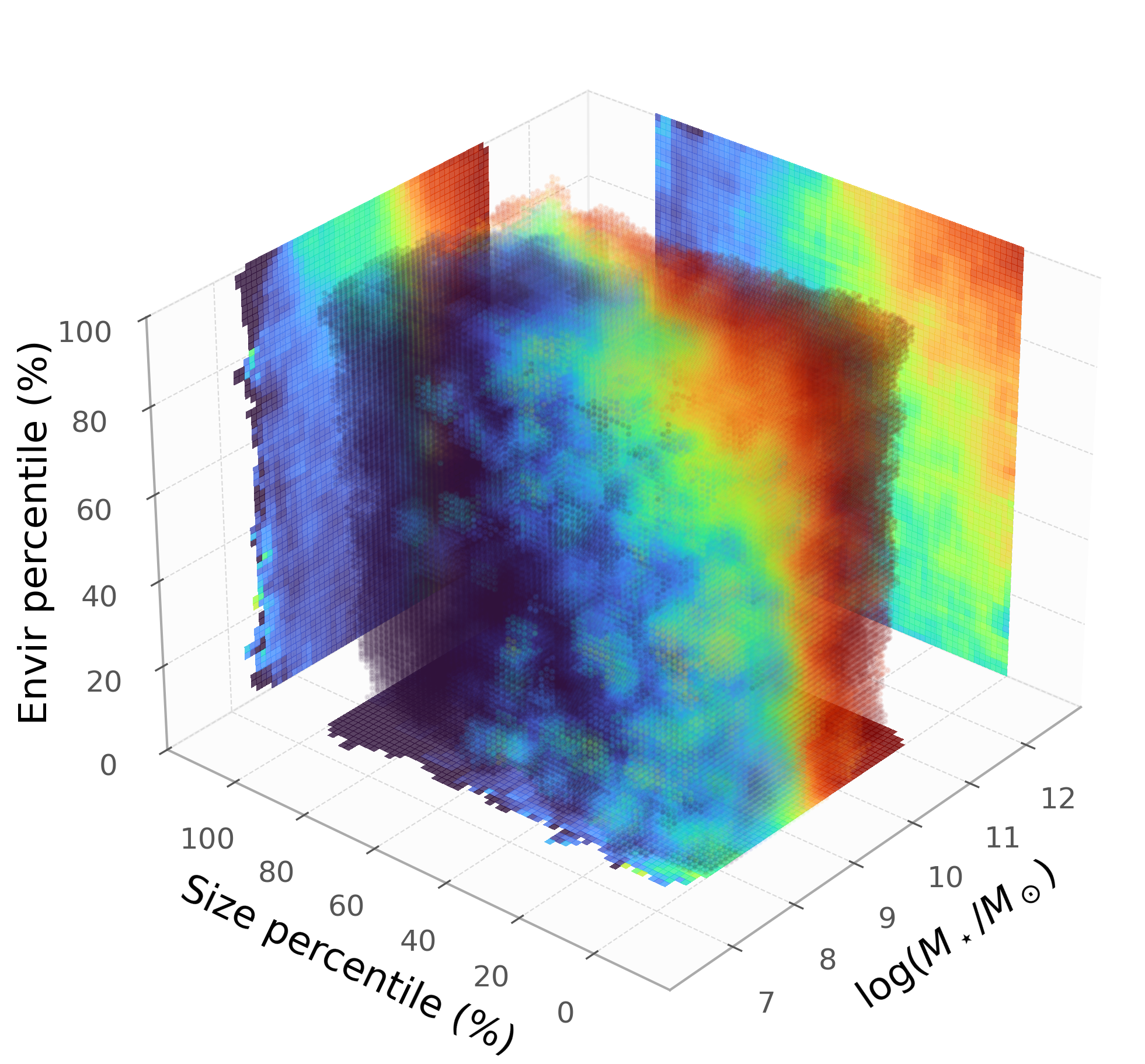}
    \caption{The red galaxy fraction, $f_{\rm red}$, in the three-dimensional parameter space defined by stellar mass, size percentile, and environmental percentile.}
\label{fig:fred_Penv}
\end{figure}

\begin{figure*}
    \centering
    \includegraphics[scale=0.425]{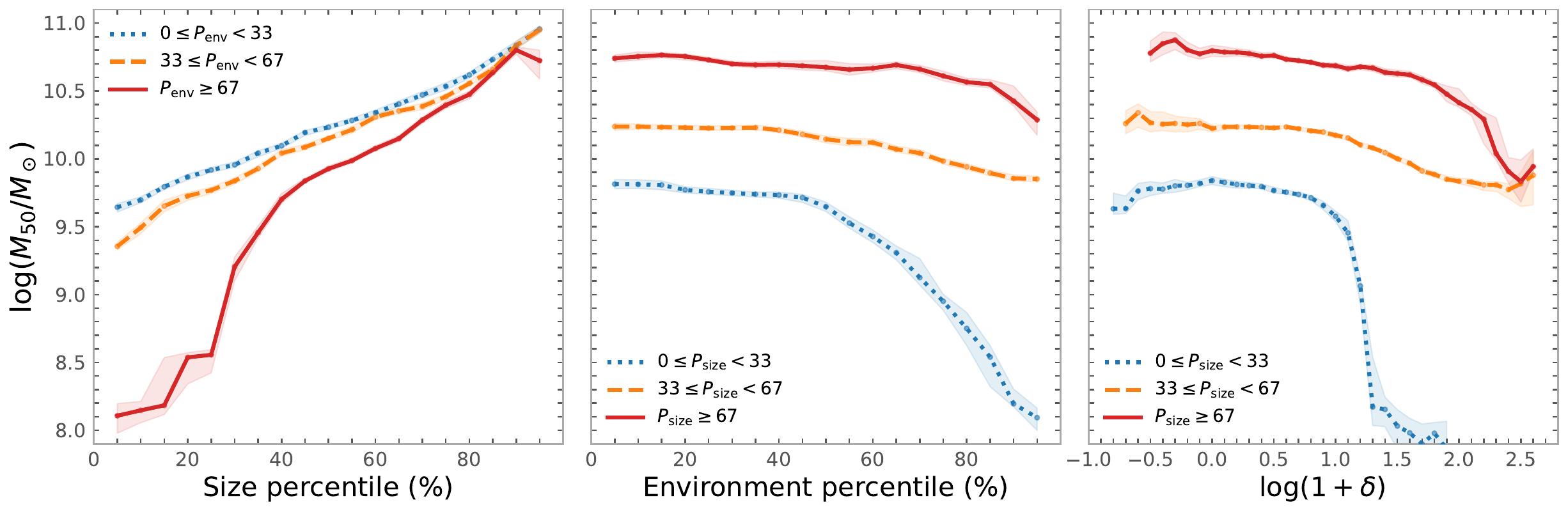}
    \caption{Characteristic quenching mass, $M_{50}$, as a function of size percentile (left), environment percentile (middle), and local overdensity (right). Different colours indicate three intervals of environment percentile in the left panel and size percentile in the middle and right panels. The shaded regions indicate the 16th--84th percentile ranges estimated from 1000 bootstrap resamples.}
    \label{fig:M50} 
\end{figure*}

\begin{figure*}
    \centering
    \includegraphics[height=0.3\textheight]{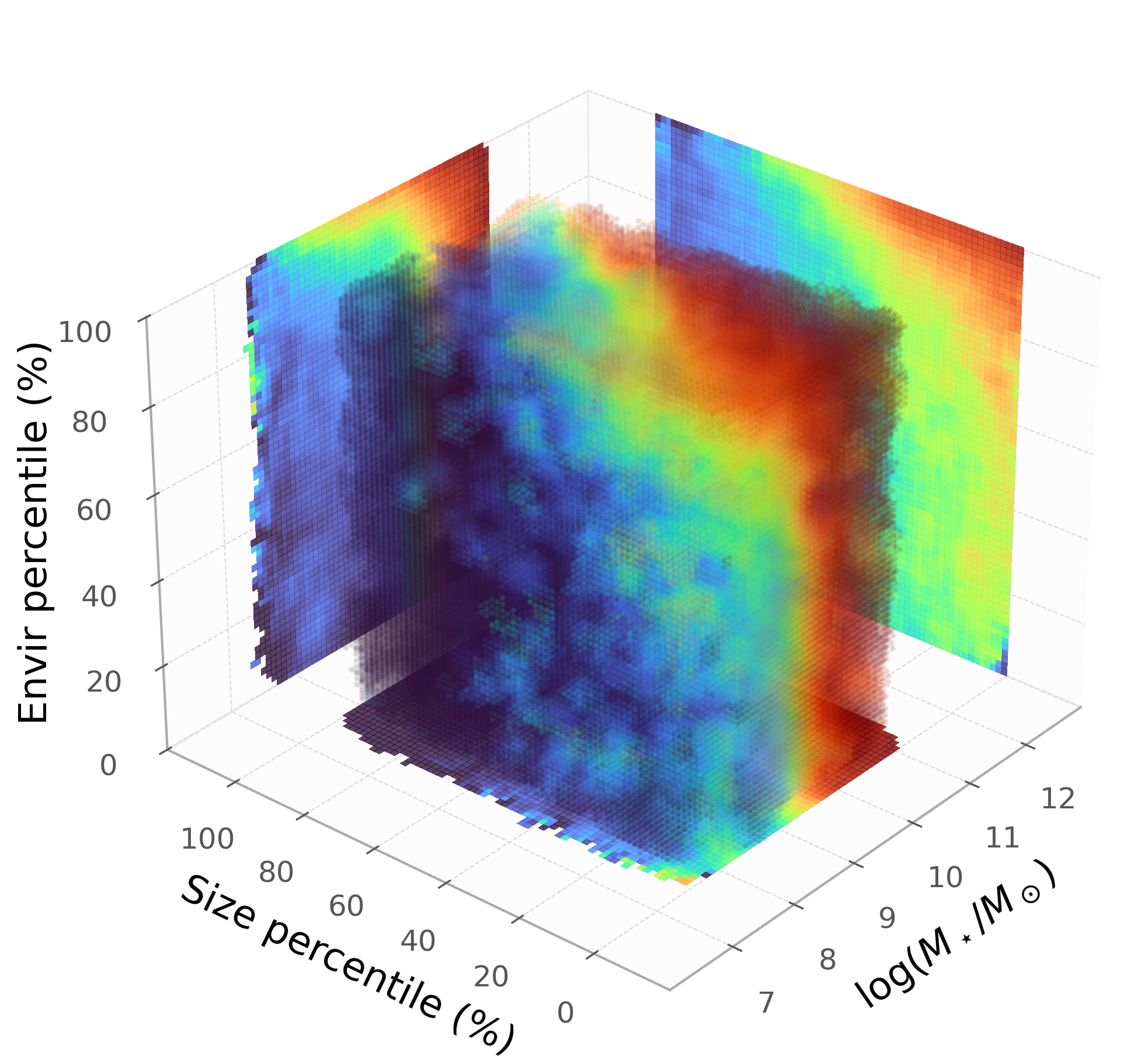}
    \includegraphics[height=0.3\textheight]{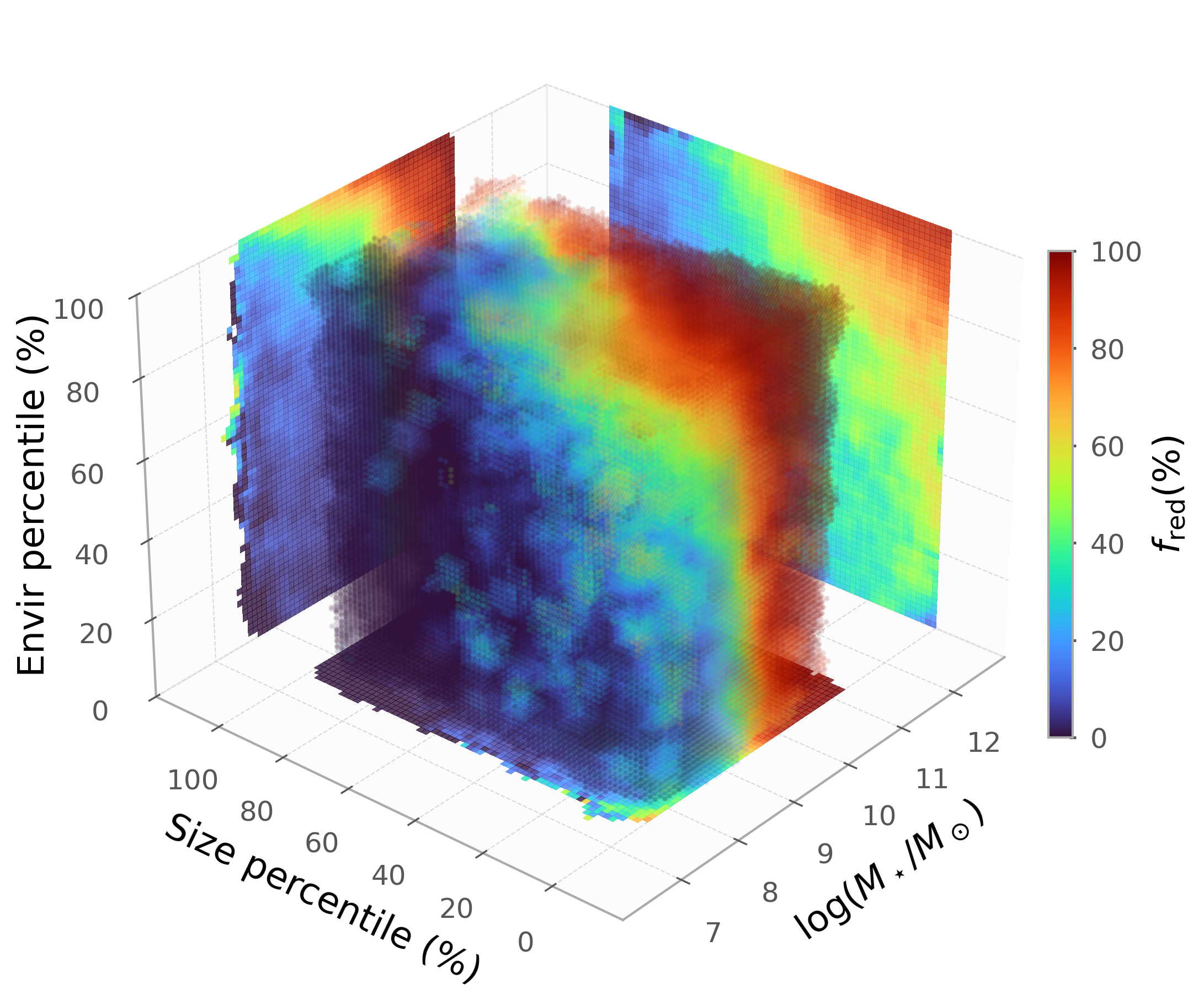}
    \caption{Three-dimensional distributions of the red galaxy fraction, $f_{\rm red}$, as a function of stellar mass, size percentile, and environment percentile, derived from two alternative density-defining populations: DDP1 ($-17.5\lesssim M_r\lesssim-16.5$; left) and DDP2 ($M_r\lesssim-16.5$; right).}
\label{fig:fred_Penv_DDP}
\end{figure*}

In the main analysis, we characterise the local environment using the overdensity, $\log(1+\delta)$, which measures the galaxy density relative to the mean density within the corresponding redshift slice ($\Delta z=0.005$). To assess the sensitivity of our results to the choice of environmental metric, we compute an environment percentile, $P_{\rm env}$, defined by ranking galaxies according to their local overdensity within a sliding stellar mass interval of width $\Delta\log(M_\star/M_\odot)=0.15$. Low and high values of $P_{\rm env}$ correspond to relatively low- and high-density environments, respectively. This follows the same approach adopted for the size percentile (Sect.~\ref{subsec:pro}), placing galaxy structure and environment on comparable percentile scales within the mass--structure--environment space.

Using $P_{\rm env}$ instead of $\log(1+\delta)$, we reconstruct the three-dimensional red galaxy fraction distribution, $f_{\rm red}(\log M_\star,P_{\rm size},P_{\rm env})$. Figure~\ref{fig:fred_Penv} shows that the red fraction remains strongly dependent on stellar mass and size percentile, while environment provides an additional modulation. Compared to the distribution based on local overdensity (Fig.~\ref{fig:fred3d}), the overall trends are preserved, although the coverage of the parameter space differs slightly at low stellar masses. We also repeat the relative importance analysis described in Sect.~\ref{subsec:importance}, with the results summarised in Table~\ref{tab:importance_robustness}. Although the individual importance values vary with the environmental parametrisation, all four statistical methods consistently identify stellar mass as the dominant predictor of the red fraction, followed by size percentile and then environment.

To further illustrate the relative effects of galaxy structure and environment on quenching, we examine the characteristic quenching mass, $M_{50}$. Figure~\ref{fig:M50} presents $M_{50}$ as a function of $P_{\rm size}$, $P_{\rm env}$, and $\log(1+\delta)$. The characteristic mass increases strongly with size percentile across different environments, indicating a persistent dependence on galaxy structure. In contrast, the environmental dependence is generally weaker and varies with size percentile, becoming particularly pronounced for compact galaxies ($P_{\rm size}<33\%$) at high environmental percentiles ($P_{\rm env}\gtrsim60\%$). These trends are consistent with the red fraction dependencies shown in Fig.~\ref{fig:fred_1d} and further illustrate the stronger overall association of quenching with galaxy structure than with environment.

Beyond the environmental parametrisation, we examine the sensitivity to the galaxy population used to trace the density field by adopting two alternative density-defining populations (DDPs). Given our redshift range ($0.003\leq z\leq0.05$) and the observed magnitude limits (see Fig.~\ref{fig:Mr_z}), a two-sided volume-limited DDP is restricted to a narrow absolute-magnitude interval ($-17.5\lesssim M_r\lesssim-16.5$; DDP1), containing 14\,407 galaxies. We also consider a less restrictive, faint-end-limited DDP ($M_r\lesssim-16.5$; DDP2), containing 77\,955 galaxies. For both configurations, we use the DDP galaxies as density tracers to estimate the projected fifth-nearest-neighbour density within $\pm3000$ km s$^{-1}$ for all galaxies. We then derive the overdensity relative to the mean density in each redshift slice and calculate mass-normalised  $P_{\rm env}$ using the same procedure as for the original environment measurements.

Using these two DDP-based environment percentiles, we repeat the three-dimensional red fraction and relative importance analyses. Figure~\ref{fig:fred_Penv_DDP} shows that both DDP configurations reproduce the main quenching trends found with the original environment definition. The corresponding importance results are included in Table~\ref{tab:importance_robustness}. Although the quantitative contributions vary between configurations, all four methods preserve the same ranking of stellar mass, size percentile, and environment.

Overall, these tests support the robustness of our main findings to the adopted environmental definitions. We therefore retain $\log(1+\delta)$ as the primary environmental metric in the main analysis, as it preserves a direct interpretation in terms of density contrast and incorporates a photometric correction to mitigate spectroscopic incompleteness, following the approach of \citet{Zarattini2025}.

\end{appendix}

\end{document}